\documentclass[10pt,leqno]{amsart}
\usepackage{graphicx}
\usepackage{indentfirst,csquotes}

\usepackage{amssymb,amsthm,amsmath,bm}
\usepackage{xcolor,paralist,hyperref,fancyhdr,etoolbox}
\newtheorem{theorem}{Theorem}[]

\newtheorem{lemma}[theorem]{Lemma}
\newtheorem{proposition}[theorem]{Proposition}

\usepackage{booktabs}   
\usepackage{float}      
\newtheorem{assumption}{Assumption}
\theoremstyle{remark}
\newtheorem{remark}{Remark}

\hypersetup{ colorlinks=true, linkcolor=black, filecolor=black, urlcolor=black }

\usepackage{lipsum}

\def\bx{\bm{X}}
\def\blx{\bm{x}}
\def\mx{\mathcal{X}}
\def\bz{\bm{Z}}
\def\blz{\bm{z}}
\def\mz{\mathcal{Z}}

\def\bth{\bm{\theta}}
\def\bl{\bm{\Lambda}}

\def\mf{\mathcal{F}}

\def\bpsi{\bm{\psi}}

\newcommand{\ind}{\bm 1}
\newcommand{\R}{\mathbb R}
\newcommand{\ip}{\xrightarrow{p}}
\newcommand{\id}{\xrightarrow{d}}

\def\tE{\text{E}}
\def\T{\text{T}}

\begin{document}
\title{On the theory of covariate-adjusted response-adaptive designs in precision medicine} 
\author[TU]{Fuyi Tu}
\author[HU]{Feifang Hu}
\date{\today}
\email{tufy@cqupt.edu.cn,feifang@gwu.edu}
\maketitle

\let\thefootnote\relax

\begin{abstract}
Clinical trials in precision medicine can exploit two types of covariates: predictive covariates that characterize treatment effect heterogeneity, and prognostic covariates that explain outcome variation. In this paper, we propose a new and general family of covariate-adjusted response-adaptive (CARA) designs in which the two types of covariates play distinct roles. Predictive covariates determine subgroup-specific allocation targets that are sequentially estimated from accumulating responses, so that more patients in each subgroup can be assigned to the treatment that benefits them. Prognostic covariates are balanced within each subgroup through a general feature map, which improves the comparability of treatment groups and thus
the precision of treatment effect estimation and the power of the trial. When the allocation targets change dynamically with the accumulating data and interact with a discontinuous randomization rule, however, the theoretical properties of such designs have not been established in the literature. To fill this gap, we develop a theoretical foundation for the proposed family, showing that the imbalance vectors remain bounded in probability under adaptive target estimation and that the realized allocation proportions are consistent and asymptotically normal. Notably, the limit of the realized allocation proportion depends on the choice of feature map and may differ from the target. We further derive the asymptotic normality of the subgroup difference-in-means estimator under a potential-outcome model, together with consistent variance estimators. Simulation studies illustrate the balancing objectives induced by different feature maps and show improved estimation precision, with confidence interval coverage close to the nominal level.
\end{abstract} 

\bigskip
\section{Introduction}

The development of precision medicine has increased the need for clinical
trials that account for heterogeneity in treatment responses across patient
populations. An overall average treatment effect may conceal clinically
important differences between subgroups, and a treatment that benefits one
subgroup may offer limited benefit to another. Enrichment designs and
adaptive trials have therefore been developed to identify potentially
benefiting populations and improve trial efficiency
\cite{freidlin2010randomized,simon2013adaptive,antoniou2016biomarker}. This raises a question for randomization: how to adapt allocation to subgroup-specific responses without losing precision in treatment comparisons.

Prognostic and predictive covariates provide different information for
addressing this challenge. Prognostic covariates explain variation in
outcomes, whereas predictive covariates characterize heterogeneity in
treatment effects \cite{polley2013statistical,ballman2015biomarker}. Although
a covariate may serve both roles, distinguishing these roles is essential during trial design.
Balancing prognostic covariates can improve
the precision of treatment comparisons, while predictive covariates can guide
subgroup-specific allocation targets. Incorporating both aspects into randomization can support these complementary objectives. Moreover, valid statistical inference under such randomization is essential for drawing sound trial conclusions.

Covariate-adaptive randomization (CAR) has been developed to improve balance between treatment groups. Classical approaches include stratification, biased-coin randomization, and minimization \cite{zelen1974randomization,efron1971forcing,pocock1975sequential}. Subsequent research has examined their implementation, balancing properties, and implications for statistical inference \cite{rosenberger2008handling,hu2012asymptotic,ma2015testing}. More recently, Ma et al. \cite{ma2024new} introduced a general feature-based framework that allows investigators to specify the covariate quantities to be balanced through a finite-dimensional feature map. This approach extends the balancing objective beyond categorical counts and provides a flexible way to incorporate continuous covariates and suitable transformations. However, incorporating dynamically estimated, subgroup-specific allocation targets introduces an additional source of adaptation that requires a separate theoretical analysis.

Response-adaptive randomization uses accumulating outcomes to modify subsequent treatment allocation. Its development includes optimal allocation rules, general asymptotic theory, and procedures accommodating both statistical efficiency and ethical objectives \cite{rosenberger2001optimal,hu2006theory,antognini2010compound,robertson2023response}. Covariate-adjusted response-adaptive randomization (CARA) further incorporates patient characteristics into this mechanism. Existing contributions include designs for responses with prognostic covariates, general families of allocation procedures, approaches adjusting for covariate imbalance, and nonparametric designs \cite{bandyopadhyay2001adaptive,zhang2007asymptotic,zhang2009new,ning2010response,hu2015unified,aletti2018nonparametric,zhu2023covariate}. In particular, Zhao et al. \cite{zhao2022incorporating} (hereafter ZMWH) distinguish prognostic and predictive covariates, integrating an ethical predictive allocation target into the CAR framework proposed by Hu and Hu \cite{hu2012asymptotic}, where a discrete prognostic covariate scheme is designed to simultaneously minimize overall, marginal, and within-stratum imbalances. Through numerical studies, they demonstrate the resulting ethical and covariate balance advantages. Qiu and Hu \cite{qiu2024adaptive} consider similar randomization procedures and provide theoretical properties of the imbalance measure with fixed estimated targets. These developments motivate a framework that brings general prognostic feature balancing and subgroup allocation targets together.

The central question is how to maintain prognostic balance within predictive subgroups when the allocation targets are continually updated from observed outcomes. This question is important because target estimation, feature balance, and actual treatment allocation are interconnected but distinct. Consistency of an estimated target does not by itself establish stability of the feature imbalance or convergence of the realized allocation proportion to that target. Moreover, a procedure designed to balance selected prognostic features need not directly control treatment counts. Without characterizing these relationships, the allocation target alone provides an incomplete description of the design, and the inference for treatment effects remains unclear. Existing CARA theory provides important results for other allocation mechanisms, but these results do not directly resolve the interaction between a changing target and a discontinuous allocation rule.

We address this question by proposing a new and general family of CARA designs and establishing its theoretical foundation. First, building on the distinct roles of the two types of covariates, the proposed framework employs a general feature map $\phi$ to specify the prognostic balancing objective within each predictive subgroup. The free choice of $\phi$ accommodates a wide range of balancing objectives, from totals of continuous prognostic covariates to counts within categorical cells. Second, we establish the asymptotic theory of the proposed designs when the
targets are continually re-estimated as data accumulate, a setting in which
existing analytical tools for fixed targets no longer apply. Our results consist of three parts. (1) We show that the imbalance vectors remain bounded in probability when the targets are updated dynamically. (2) We establish the convergence and asymptotic normality of the realized allocation proportions and show that their limit depends on the feature map. When the linear span of $\phi$
contains the constant function, the realized proportion converges to the
target, with asymptotic variance twice that of the estimated target;
otherwise, the design controls only the weighted imbalance in the
prognostic features rather than the treatment counts, so the realized allocation
proportion generally converges to a limit different from the target. (3) We establish the asymptotic normality of the subgroup
difference-in-means estimator and provide consistent variance estimators
that account for the variance reduction achieved by balancing, which the
conventional two-sample variance estimator ignores. Together, these results clarify what the proposed design balances, how that balance translates into realized allocation, and how it affects treatment effect estimation.

Simulation studies examine prognostic balance, treatment allocation, estimation precision, and confidence interval coverage. They assess how different feature maps translate the proposed framework into distinct balancing objectives and evaluate the corresponding inferential performance. The remainder of this paper is organized as follows. Section 2 presents the proposed CARA family and its asymptotic properties. Section 3 develops subgroup treatment effect inference. Section 4 reports simulation results, and Section 5 concludes with a discussion. All proofs are deferred to the Appendix.

\section{CARA design and asymptotic properties}

For participant $i=1,\ldots,n$, we observe an outcome $Y_i$, a binary treatment indicator $T_i \in \{0,1\}$, with $0$ referring to the control group and $1$ referring to the treatment group, a vector of prognostic covariates $\bz_i\in\mz$ which can be continuous, and a vector of predictive covariates $\bx_i$ taking values in a finite set $\mx$. To rule out degenerate cases, we assume that $p_{\blx}=P(\bx_n=\blx)>0$ for all $\blx \in \mx$. Let $\rho_{\bth}(\blx)\in(0,1)$ denote the target allocation proportion under covariate profile $\bx = \blx$, indexed by a parameter vector $\bth\in\Theta$, where $\Theta\subseteq\mathbb R^k$ is the parameter space and $\bth_0\in\Theta$ is the true parameter value. For $t\in\{0,1\}$, let $\mu_t(x)=\tE(Y\mid T=t,X=x)$ and $\sigma_t^2(x)=\mathrm{Var}(Y\mid T=t,X=x)$ denote the conditional mean and variance of the response, with $p_t(x)=\mu_t(x)$ the success probability for binary responses. Depending on the primary objective, the choice of $\rho_{\bth}(\blx)$ generally falls into four main directions. First, efficiency-oriented targets aim to minimize the asymptotic variance of the average treatment effect estimator, such as the conditional Neyman allocation $\rho(x)=\sigma_1(x)/\{\sigma_1(x)+\sigma_0(x)\}$ \cite{hahn2011adaptive}. Second, ethics-oriented targets skew allocation toward the treatment that is more beneficial for the incoming patient, as in the odds-ratio rule $\widehat{\mathrm{OR}}(x)/\{1+\widehat{\mathrm{OR}}(x)\}$ \cite{rosenberger2001covariate}. Third, constrained optimization targets strike a balance by minimizing the expected number of failures subject to a fixed variance constraint of the treatment effect estimator; evaluated at $x$, this yields the RSIHR allocation $\sqrt{p_1(x)}/\{\sqrt{p_1(x)}+\sqrt{p_0(x)}\}$ for binary responses \cite{rosenberger2001optimal} and $\sigma_1(x)\sqrt{\mu_0(x)}/\{\sigma_1(x)\sqrt{\mu_0(x)}+\sigma_0(x)\sqrt{\mu_1(x)}\}$ for positive continuous responses \cite{zhang2006response}. Fourth, hybrid targets directly combine efficiency and ethical criteria through a tuning parameter that governs their trade-off \cite{baldi2012multi,hu2015unified}.

Let $W_i=(Y_i,T_i,\bx_i,\bz_i)$ denote the observed data vector of the $i$-th patient, and let $\mf_n=\sigma(W_1,\ldots,W_n)$ be the $\sigma$-field generated by the historical information up to time $n$. The parameter is estimated using the observed treatment assignments, responses, and covariates. Let $\hat\bth_n\in\Theta$ denote the resulting $\mf_n$-measurable estimator of $\bth_0$, and define the estimated target by $\rho_{\hat\bth_n}(\blx)$. Throughout, the parameter is subgroup-specific. We write
$\bth=(\bth(\blx))_{\blx\in\mx}$, where $\bth(\blx)$ collects the
parameters for subgroup $\blx$ and $\Theta=\prod_{\blx\in\mx}\Theta_{\blx}$,
and the target $\rho_{\bth}(\blx)$ depends on $\bth$ only through
$\bth(\blx)$. Accordingly, $\hat\bth_n=(\hat\bth_n(\blx))_{\blx\in\mx}$,
where $\hat\bth_n(\blx)$ is computed from subgroup-$\blx$ data only and is
measurable with respect to $\sigma\{W_i: i\leq n,\ \bx_i=\blx\}$. In
particular, $\rho_{\hat\bth_n}(\blx)$ changes only when a subgroup-$\blx$
patient is enrolled. We next introduce a new family of CARA designs that combines subgroup-specific allocation targets with general prognostic feature balancing.

\subsection{A new family of CARA designs}
\begin{enumerate}
    \item Fix an initial parameter $\hat\bth_0\in\Theta$. The first $2K (K>0)$ patients are assigned to the treatment group and control group equally based on complete randomization or some restricted randomization. Initialize $\bl_0(\blx) = 0$ for every $\blx \in \mx$.

    \item Suppose that $n-1$ patients have been assigned and their outcomes observed. For the $n$-th patient with covariate profile $\bx_n$, we compute the estimated target $\rho_{\hat{\bth}_{n-1}}(\bx_n)$, which uses the information $W_i$ from previous patients with $\bx_i = \bx_n$.

    \item Let $\phi:\mz\to\mathbb{R}^d$ be a pre-specified prognostic balance feature map. Within each predictive profile, we define and maintain a separate imbalance vector
    $$
    \bl_{n-1}(\blx)
    =
    \sum_{i=1}^{n-1}\bm1_{\{\bx_i=\blx\}}\left\{T_i-\rho_{\hat{\bth}_{i-1}}(\blx)\right\}\phi(\bz_i).
    $$
    If the $n$-th patient were assigned to treatment $t\in\{0,1\}$, the updated imbalance vector would be
    $$
    \bl_n(\bx_n;t)=\bl_{n-1}(\bx_n)+(t-\rho_{\hat{\bth}_{n-1}}(\bx_n))\phi(\bz_n) .
    $$
    \item Let $\operatorname{Imb}_n(\bx_n;t)=\|\bl_n(\bx_n;t)\|^2$ denote the imbalance measure when assigning the $n$-th patient to treatment ($t=1$) or control ($t=0$). Then, the difference in imbalance between assigning the $n$-th patient to treatment versus control is given by
    $$
    \Delta_n
    =
    \operatorname{Imb}_n(\bx_n;1)-\operatorname{Imb}_n(\bx_n;0)
    =
    2\phi(\bz_n)^\T\bl_{n-1}(\bx_n)+\big\{1-2\rho_{\hat{\bth}_{n-1}}(\bx_n)\big\}\phi(\bz_n)^\T\phi(\bz_n).
    $$

    \item Next, we assign the $n$-th patient to treatment $1$ with probability $g(\Delta_n)$, where the allocation function $g:\mathbb{R}\to(0,1)$ should satisfy (1) $0<g(\Delta)<1$; (2) $g(-\Delta)=1-g(\Delta)$ for $\Delta \neq 0$; (3) $g(\Delta) < 0.5$ when $\Delta > 0$.
    A common choice is the biased-coin function
    \begin{equation*}
        g(\Delta) =
        \left\{\begin{aligned}
            q, &\text{ if } \Delta>0, \\
            \frac{1}{2}, &\text{ if } \Delta=0, \\
            p, &\text{ if } \Delta<0,
        \end{aligned}\right.
    \end{equation*}
    where $p+q=1$ and $p>1/2$. We will use this function throughout the paper.
\end{enumerate}
\begin{remark}
To systematically prevent severe imbalance, we keep the estimated allocation probabilities strictly away from the boundaries, while requiring $g$ to correct imbalance more strongly than the target allocation. Specifically, there exist constants $0<\varepsilon < 1/2, a_g > 0$ such that $\varepsilon \leq \rho_{\hat{\bth}_{i-1}}(\bx_i) \leq 1- \varepsilon$, and we choose $q\leq \varepsilon - a_g$. The value of $g(\Delta)$ at $\Delta=0$ can be chosen arbitrarily in $[q,p]$ without affecting the large-sample properties. Here, we set $g(0)=1/2$ as a natural and convenient choice.
\end{remark}

\subsection{Boundedness of the imbalance vector}

Ensuring that the imbalance remains bounded plays a pivotal role in preventing severe covariate disparities and justifying corresponding statistical properties. To this end, under the conditions outlined below, we prove that the profile-specific prognostic imbalance vectors are bounded in probability.

\begin{assumption}
\label{assum::bound}
There exists a constant $0<\varepsilon<1/2$ such that for all $\blx \in \mx, \varepsilon \leq \rho_{\hat{\bth}_n}(\blx)\leq 1-\varepsilon$.
\end{assumption}

Assumption~\ref{assum::bound} requires the estimated target allocation to be uniformly bounded away from 0 and 1. Together with the specified choice of $g$, this condition prevents the adaptive procedure from becoming nearly deterministic and ensures that both treatment arms continue to receive patients for every value of the predictive covariate. In practice, this condition can be enforced by using the truncated target allocation $\rho_{\bth}^{\,\varepsilon}(\blx)=\min\{1-\varepsilon,\max[\varepsilon,\rho_{\bth}(\blx)]\}$. For notational simplicity, we use \(\rho_{\bth}(\blx)\) to denote the truncated target allocation for every $\bth \in \Theta$ throughout this paper.

\begin{assumption}\label{assum::ind}
The vectors $\{Y_i(0),Y_i(1),\bx_i,\bz_i\}_{i=1}^n$ are independently and identically distributed across subjects. Moreover, $
\bx_i$ and $\bz_i$ are independent, and treatment assignment is conditionally independent of the potential outcomes given the observed history and current covariates: $
T_i \perp \{Y_i(0),Y_i(1)\} \mid \mf_{i-1},\bx_i,\bz_i$.
\end{assumption}

\begin{assumption}\label{assum::subgaussian}There exists $\lambda > 0, C < \infty$ such that $\tE[\exp\{\lambda\|\phi(\bz)\|^2\}] \leq C$, that is, the feature map $\phi(\bz)$ is sub-Gaussian.
\end{assumption}

\begin{theorem}\label{prop::bp}
Under Assumptions~\ref{assum::bound}--\ref{assum::subgaussian}, for the proposed CARA family, the adaptive imbalance vector
$$
\bl_n(\blx)
=
\sum_{i=1}^n\bm1_{\{\bx_i=\blx\}}\left\{T_i-\rho_{\hat{\bth}_{i-1}}(\blx)\right\}\phi(\bz_i)
$$
satisfies $\|\bl_n(\blx)\|=O_p(1)$ for every $\blx\in\mx$. Since $\mx$ is finite, these bounds hold jointly.
\end{theorem}
\begin{remark}
Our imbalance vector extends the fixed-target formulation commonly
used in adaptive randomizations, where the target is
typically $1/2$ for equal allocation.
Choosing $\phi(Z)\equiv1$ captures treatment count imbalance
\cite{efron1971forcing}; indicators of marginal covariate levels
and joint strata capture marginal and within-stratum imbalances
\cite{pocock1975sequential,hu2012asymptotic}; and general feature
maps permit broader covariate balancing \cite{ma2024new}.
In our proposed design, the target
$\rho_{\hat\bth_{i-1}}(\blx)$ is updated using accumulating
response and covariate information, combining prognostic feature
balance with allocation adapted to subgroup-specific treatment
benefits, as motivated by precision medicine.
\end{remark}

\subsection{Convergence of allocation proportions}
We first establish consistency of the parameter estimates and the resulting allocation targets. To accommodate estimation under adaptive treatment assignments, we impose a martingale representation with a negligible remainder.

\begin{assumption}[Martingale representation for parameter estimation]
\label{assum::martingale-rep}
The estimator admits the representation
\[
\hat\bth_n-\bth_0
=
\frac1n\sum_{i=1}^n
\sum_{\blx\in\mx}\bm1_{\{\bx_i=\blx\}}
\left\{
T_i\bpsi_1(W_i,\blx)
+(1-T_i)\bpsi_0(W_i,\blx)
\right\}(1+o(1))
+o(n^{-1/2})\qquad\text{a.s.},
\]
where $\bpsi_t(\cdot,\blx)$, $t\in\{0,1\}$, are fixed measurable vector-valued functions satisfying $
\tE\{\bpsi_t(W_i,\blx)
\mid\mf_{i-1},\bx_i=\blx,\bz_i,T_i=t\}=0$
and $
\tE\|\bpsi_t(W_i,\blx)\|^2<\infty$.
\end{assumption}

\begin{assumption}\label{assum::rho-continuity}
For every $\blx\in\mx$, the map $\bth\mapsto\rho_{\bth}(\blx)$ is continuous at $\bth_0$.
\end{assumption}

Assumption~\ref{assum::martingale-rep} requires an asymptotic
martingale representation of the estimation error.
Such representations can be established for maximum likelihood
and least-squares estimators under suitable model-specific
regularity conditions; see Section 3 of
\cite{zhang2007asymptotic}. Assumption~\ref{assum::rho-continuity} then
transfers parameter consistency to the subgroup-specific allocation target. We thus obtain the following consistency result.
\begin{proposition}[Consistency of parameter estimates and allocation targets]
\label{prop::consistency}
Suppose Assumptions~\ref{assum::bound}--\ref{assum::subgaussian},
\ref{assum::martingale-rep} and \ref{assum::rho-continuity} hold. Then
$$\hat\bth_n - \bth_0 = O(\sqrt{\log\log n /n}) \qquad \text{a.s.}$$
and for every $\blx\in\mx, \rho_{\hat\bth_n}(\blx) \to \rho_{\bth_0}(\blx)$ a.s.
\end{proposition}

Let $N_{n,t}(\blx)=\sum_{i=1}^n\ind_{\{\bx_i=\blx\}}\ind_{\{T_i=t\}}$
and $N_n(\blx)=N_{n,0}(\blx)+N_{n,1}(\blx)$. Proposition~\ref{prop::consistency} establishes consistency of the
estimated target, but does not by itself establish convergence of
the realized allocation proportion $N_{n,1}(\blx)/N_n(\blx)$ or identify its limit.
This distinction arises because the design balances feature
totals, which need not determine treatment counts. For a fixed
target $r\in(0,1),
\bl_n(\blx)=(1-r)S_1(\blx)-rS_0(\blx)$, with $S_t(\blx)=\sum_{i=1}^n
\ind_{\{\bx_i=\blx,T_i=t\}}\phi(\bz_i)$.
If the features span the constant function, so that
$\mathbf a^\T\phi(\bz)=1$ almost surely for some vector $\mathbf a$,
then
\[
\mathbf a^\T\bl_n(\blx)
=N_{n,1}(\blx)-rN_n(\blx).
\]
Thus the imbalance vector also controls treatment-count deviations
from the target. In the adaptive procedure, the fixed target is replaced by the estimated target. Without a constant direction, feature balance alone does not
guarantee target allocation, and the realized allocation proportion
may converge to a different limit. The proposed CARA family accommodates both prognostic feature balancing alone and its combination with treatment-count balance relative to the allocation targets. We refer to the former as CARA with feature balance only (CARA-FB) and to the latter as CARA with count balance (CARA-CB). A natural way to obtain a CARA-CB design from any feature map $\phi$ is to augment it with a constant, as given by $(1,\phi(\bz)^\T)^\T$. We treat the two classes separately, beginning with CARA-CB.

\begin{theorem}[Realized allocation proportion under CARA-CB]\label{thm::cb}
  Suppose the linear span of the features contains the constant function, and
Assumptions~\ref{assum::bound}--\ref{assum::subgaussian},
\ref{assum::martingale-rep} and \ref{assum::rho-continuity} hold. Then for every $\blx\in\mx$,
\[
\frac{N_{n,1}(\blx)}{N_n(\blx)} \to \rho_{\bth_0}(\blx) \qquad \text{a.s.}
\]
\end{theorem}
Theorem~\ref{thm::cb} shows that, under the stated assumptions,
including the constant function in the feature span ensures
that the realized allocation proportion converges to the
subgroup-specific target. We therefore recommend CARA-CB
when adherence to these targets is a primary design objective.

To develop a more complete understanding of realized allocation
proportions, we also investigate CARA-FB, where prognostic feature
balance does not directly determine treatment counts. We establish
allocation convergence through the long-run behavior of the imbalance
process under an additional condition on the feature distribution. Define
$
W_\phi
=
\operatorname{span}\bigl(\operatorname{supp}\{\phi(\bz)\}\bigr)
$
as the linear subspace generated by the possible prognostic feature vectors. Here $\operatorname{supp}\{\phi(\bz)\}$ denotes the support of the
distribution of $\phi(\bz)$, and
$\operatorname{span}$ denotes the set of all finite linear
combinations of elements of that support. With zero initial imbalance, every update lies in $W_\phi$, so the profile-specific imbalance process remains in this subspace. Assume $\dim W_\phi\geq1$, and use an orthonormal identification of $W_\phi$ with
$\R^{\dim W_\phi}$. Write $\lambda_{W_\phi}$ for Lebesgue measure on this space. For $\bth\in\Theta$ and $\blx\in\mx$, define $P_{\bth,\blx}$ as the parameter-indexed transition kernel for the imbalance vector $\bl(\blx)$ on $W_\phi$, and $P_{\bth_0,\blx}$ as the transition kernel induced by fixing the parameter at $\bth_0$. These kernels are indexed by the full trial sequence. The following assumption ensures that the imbalance process under the fixed kernel $P_{\bth_0,\blx}$ is well behaved, which in turn allows us to characterize the realized allocation proportion for CARA-FB.

\begin{assumption}\label{assum::conv}
Write $\Gamma_\phi$ for the law of $\phi(\bz)$. There exist an integer
$n_c\geq1$, a constant $c_f \in(0,1]$, and a probability density
$f_c$ with respect to $\lambda_{W_\phi}$ such that, for every Borel set $A$,
\begin{equation}\label{eq:spreadout}
\Gamma_\phi^{*n_c}(A)\geq c_{f}\int_A f_c(v)\,\lambda_{W_\phi}(dv).
\end{equation}
Here $\Gamma_\phi^{*n_c}$ denotes the $n_c$-fold convolution of
$\Gamma_\phi$.
\end{assumption}

Assumption~\ref{assum::conv} constitutes a spread-out condition, requiring the distribution of a finite sum of independent random vectors to possess a nonvanishing absolutely continuous component on the feature space $W_\phi$, which guarantees accessibility and the existence of petite sets for the Markov chain. We first apply it to the idealized chain in which the parameter is fixed at its true value $\bth_0$, whose long-run behavior is described below.

\begin{proposition}\label{prop:lk}
Under Assumptions~\ref{assum::bound}--\ref{assum::subgaussian} and \ref{assum::conv}, the fixed transition kernel
$P_{\bth_0,\blx}$ admits a unique invariant probability distribution
$\mu_{\bth_0,\blx}$ on $W_\phi$, which is absolutely continuous with respect
to $\lambda_{W_\phi}$. Moreover, for some $s>0$, the kernel is
$V$-geometrically ergodic with $V(l)=\exp(s\|l\|)$, and
$\mu_{\bth_0,\blx}(V)<\infty$.
\end{proposition}

Proposition~\ref{prop:lk} shows that, under the true parameter, the imbalance process converges geometrically fast to a unique stationary distribution. Because the assignment probability at each step is a function of the current imbalance state, the long-run proportion of patients assigned to treatment among patients in subgroup $\blx$ equals the stationary expectation of this probability. To make this precise, we introduce the following quantities. For $\bth\in\Theta$, a current profile-specific imbalance state $\bl\in\mathbb{R}^d$, a predictive profile $\blx\in\mx$, and prognostic covariates $\blz\in\mz$, define the state-dependent treatment assignment probability
\begin{equation}\label{eq:omega-definition}
\omega_{\bth}(\bl,\blx,\blz)
:=g\!\left(2\phi(\blz)^\T\bl+
\{1-2\rho_{\bth}(\blx)\}\|\phi(\blz)\|^2\right).
\end{equation}
For the parameter-indexed transition kernel $P_{\bth,\blx}$, define $\bar\omega_{\bth,\blx}(\bl)
=\tE\{\omega_{\bth}(\bl,\blx,\bz)\mid\bx=\blx\}$ as the assignment probability averaged over the conditional distribution of prognostic covariates given the predictive covariate.
When $P_{\bth,\blx}$ has an invariant distribution $\mu_{\bth,\blx}$, define $\nu_{\bth}(\blx)=\int\bar\omega_{\bth,\blx}(\bl)\mu_{\bth,\blx}(d\bl)$. We establish the following consistency results for the realized allocation proportion.

\begin{theorem}\label{thm:realized-const}
Suppose Assumptions~\ref{assum::bound}--\ref{assum::subgaussian},
\ref{assum::martingale-rep}, \ref{assum::rho-continuity} and~\ref{assum::conv} hold. Then for every $\blx \in \mx$,
  $$\frac{N_{n,1}(\blx)}{N_n(\blx)} \to \nu_{\bth_0}(\blx) \qquad \text{a.s.}$$
\end{theorem}

\begin{remark}
The limit $\nu_{\bth_0}(\blx)$ reflects the long-run interaction
between the feature distribution and the allocation rule, and
need not coincide with $\rho_{\bth_0}(\blx)$.
Such a discrepancy may alter the intended allocation toward
subgroup-specific treatment benefits, even when the target is
consistently estimated. From this clinical perspective, we
recommend CARA-CB to preserve the allocation objectives encoded
by the targets.
\end{remark}

\subsection{Asymptotic normality of allocation proportions}
The preceding results describe the limits of the estimated targets and the
realized allocation proportions. We now study their variability. The analysis
relies on a first-order expansion of the allocation target in the parameter, so
we strengthen Assumption~\ref{assum::rho-continuity} to differentiability.
\begin{assumption}
\label{assum::rho-smooth}
For $\blx\in\mx$, the map
$\bth\mapsto\rho_{\bth}(\blx)$ is twice continuously
differentiable in a neighborhood of $\bth_0$, and $\rho_{\bth_0}(\blx)\in(\varepsilon,1-\varepsilon)$.
\end{assumption}

Combined with the martingale representation in
Assumption~\ref{assum::martingale-rep}, this allows us to apply the martingale
central limit theorem to $\hat\bth_n$ and the delta method to $\rho_{\hat\bth_n}$.
Let $W_i(t)=(Y_i(t),t,\bx_i,\bz_i)$ and write
$\Xi_t(\blx,z)=\tE\{\bpsi_t(W_i(t),\blx)\bpsi_t(W_i(t),\blx)^\T\mid\bx_i=\blx,\bz_i=z\}$
for $t\in\{0,1\}$. Denote the combined influence contribution in
Assumption~\ref{assum::martingale-rep} by $
\bpsi_i=\sum_{\blx\in\mx}\ind_{\{\bx_i=\blx\}}
\{T_i\bpsi_1(W_i,\blx)+(1-T_i)\bpsi_0(W_i,\blx)\}$.
We assume that the predictable covariance of the parameter influence
martingale stabilizes at a deterministic limit. This condition is imposed
for both CARA-CB and CARA-FB and allows the conditional second moments
to depend on the prognostic covariates.
\begin{assumption}[Convergence of the predictable covariance]
\label{assum::influence-covariance}
There exists a finite deterministic positive semidefinite matrix
$\Sigma_{\bth_0}$ such that $n^{-1}\sum_{i=1}^n\tE(\bpsi_i\bpsi_i^\T\mid\mf_{i-1})
\ip\Sigma_{\bth_0}$.
\end{assumption}
This assumption can be established through occupation-measure convergence, suitable approximations, and integrability. We therefore impose this convergence as a general requirement, leaving the specific form of $\Sigma_{\boldsymbol{\theta}_0}$ to be verified for different procedures and estimators.
\begin{proposition}[Asymptotic normality of parameter estimates and allocation targets]
\label{prop::clt}
Suppose Assumptions~\ref{assum::bound}--\ref{assum::subgaussian},
\ref{assum::martingale-rep}, \ref{assum::rho-smooth} and
\ref{assum::influence-covariance} hold. Then
\[
\sqrt n(\hat\bth_n-\bth_0)\id \mathcal{N}(0,\Sigma_{\bth_0})\quad \text{and} \quad
\sqrt n\{\rho_{\hat\bth_n}(\blx)-\rho_{\bth_0}(\blx)\}
\id \mathcal{N} \big(0,\sigma_\rho^2(\blx)\big)
\]
for every $\blx\in\mx$, where
$\sigma_\rho^2(\blx)=\dot\rho_{\bth_0}(\blx)^\T\Sigma_{\bth_0}\dot\rho_{\bth_0}(\blx)$.
\end{proposition}

Proposition~\ref{prop::clt} gives the asymptotic variance $\sigma_\rho^2(\blx)$
of the terminal estimate of the target. However, the realized allocation proportion is determined by all assignments made with the updated estimates $\rho_{\hat{\bth}_{i-1}}(\blx)$, so the estimation errors of the early stages continue to affect it. Under CARA-CB, treatment-count balance ties the number of treated patients to the cumulative estimated targets up to an
imbalance term of smaller order, so the fluctuation of the realized proportion
is driven by the accumulated estimation error alone. As a result, its
asymptotic variance is inflated to twice $\sigma_\rho^2(\blx)$.

\begin{theorem}[Asymptotic normality of the realized allocation proportion under CARA-CB]
\label{thm::cb-clt}
Suppose Assumptions~\ref{assum::bound}--\ref{assum::subgaussian},
\ref{assum::martingale-rep}, \ref{assum::rho-smooth} and
\ref{assum::influence-covariance} hold. Then, for CARA-CB and $\blx\in\mx$,
\[
\sqrt n\left\{\frac{N_{n,1}(\blx)}{N_n(\blx)}-\rho_{\bth_0}(\blx)\right\}
\id\mathcal{N} \{0,2\sigma_\rho^2(\blx)\}.
\]
\end{theorem}

For CARA-FB, the realized proportion converges to $\nu_{\bth_0}(\blx)$, which in general differs from $\rho_{\bth_0}(\blx)$, and the fluctuations of the imbalance process also
contribute to the limit. A central limit theorem therefore requires smoothness of the map $\bth\mapsto\nu_{\bth}(\blx)$ and a martingale approximation for the adaptive term generated by the imbalance chain.

\begin{assumption}[Smoothness of the invariant allocation mean]
\label{assum::nu-smooth}
For $\blx\in\mx$, the map $\bth\mapsto\nu_{\bth}(\blx)$ is twice
continuously differentiable in a neighborhood of $\bth_0$, with gradient
$\dot\nu_{\bth_0}(\blx)$ at $\bth_0$.
\end{assumption}

To handle the adaptive term, we
decompose the one-step deviation into martingale differences. Let
$\pi_i=P(T_i=1\mid\mf_{i-1},\bx_i,\bz_i)
=\omega_{\hat\bth_{i-1}}\{\bl_{i-1}(\bx_i),\bx_i,\bz_i\}$, and define
\begin{align}\label{eq:eta}
\eta_{i,\blx}
={}&\bm1_{\{\bx_i=\blx\}}(T_i-\pi_i)
+\bm1_{\{\bx_i=\blx\}}
\{\pi_i-\bar\omega_{\hat\bth_{i-1},\blx}(\bl_{i-1}(\blx))\}\notag\\
&+\{\bm1_{\{\bx_i=\blx\}}-p_{\blx}\}
\{\bar\omega_{\hat\bth_{i-1},\blx}(\bl_{i-1}(\blx))
-\nu_{\hat\bth_{i-1}}(\blx)\}.
\end{align}
The three components respectively center the treatment randomization, the
incoming prognostic feature, and the incoming subgroup indicator, and
$\{\eta_{i,\blx}\}$ is a martingale difference sequence, as verified in the
proof. Then, we have
\begin{equation}\label{eq:one-step-allocation-decomposition}
\bm1_{\{\bx_i=\blx\}}\{T_i-\nu_{\hat\bth_{i-1}}(\blx)\}
=\eta_{i,\blx}
+h_{\hat\bth_{i-1},\blx}\{\bl_{i-1}(\blx)\},
\end{equation}
where $h_{\bth,\blx}(\bl)=p_{\blx}\{\bar\omega_{\bth,\blx}(\bl)-\nu_{\bth}(\blx)\}$.
Thus, after removing the martingale differences, the remaining sum is
$\sum_i h_{\hat\bth_{i-1},\blx}\{\bl_{i-1}(\blx)\}$, which requires a separate martingale approximation.

\begin{assumption}[Martingale approximation of the adaptive term]
\label{assum::ma}
For $\blx\in\mx$, there exists an $\{\mf_i\}$-adapted
sequence $\{\zeta_{i,\blx}\}_{i\geq1}$ such that
$\tE(\zeta_{i,\blx}\mid\mf_{i-1})=0$ and
\begin{equation}\label{eq:ma}
\frac1{\sqrt n}\sum_{i=1}^n
h_{\hat\bth_{i-1},\blx}\{\bl_{i-1}(\blx)\}
=\frac1{\sqrt n}\sum_{i=1}^n\zeta_{i,\blx}+o_p(1).
\end{equation}
\end{assumption}

\begin{remark}
We retain \eqref{eq:ma} as a high-level assumption to cover distinct verification approaches across CARA designs. For CARA-CB, projecting the imbalance vector onto the constant direction directly links treatment counts to cumulative target estimates, establishing the martingale approximation under imbalance stability and target convergence without requiring Poisson solution regularity. For CARA-FB, verification instead relies on Poisson-equation methods and quantitative remainder control \cite{fort2014central}, depending on procedure-specific regularity and stability. Formulating \eqref{eq:ma} generally allows the allocation CLT to apply whenever the approximation and relevant moment conditions hold.
\end{remark}

To describe the joint fluctuations of the assignment-related martingale
and the accumulated parameter-estimation errors, let
$H_j=\sum_{k=1}^j k^{-1}$, $H_0=0$, and define $
w_{n,i}=H_{n-1}-H_{i-1}\quad(1\leq i<n),\qquad w_{n,n}=0$. These weights arise from accumulating the sequential parameter-estimation
errors. Let $q_{i,\blx}=\eta_{i,\blx}+\zeta_{i,\blx}$ and
$\boldsymbol U_{n,i,\blx}=(q_{i,\blx},w_{n,i}\bpsi_i^\T)^\T$.

\begin{assumption}[Joint conditional variance and moment conditions]
\label{assum::bracket}
For every $\blx\in\mx$ with
$p_{\blx}>0$, there exist $\Sigma_A(\blx)\geq0$ and $C_A(\blx)$ such that
\begin{equation}\label{eq:bracket}
\frac1n\sum_{i=1}^n\tE(\boldsymbol U_{n,i,\blx}\boldsymbol U_{n,i,\blx}^\T\mid\mf_{i-1})
\ip
\begin{pmatrix}
\Sigma_A(\blx)&C_A(\blx)^\T\\
C_A(\blx)&2\Sigma_{\bth_0}
\end{pmatrix},
\end{equation}
and $n^{-1}\sum_{i=1}^n\tE(|q_{i,\blx}|^{2+\delta}\mid\mf_{i-1})=O_p(1)$
for some $\delta>0$.
\end{assumption}

\begin{theorem}[Central limit theorem for the realized allocation proportion under CARA-FB]
\label{thm:estimated-clt}
Suppose the conditions of Theorem~\ref{thm:realized-const} and
Proposition~\ref{prop::clt} hold, together with
Assumptions~\ref{assum::nu-smooth}--\ref{assum::bracket}. Then for $\blx\in\mx$,
\[
\sqrt n\left\{\frac{N_{n,1}(\blx)}{N_n(\blx)}-\nu_{\bth_0}(\blx)\right\}
\id\mathcal{N} \{0,\Omega_{\mathrm{alloc}}(\blx)\},
\]
where
\begin{equation}\label{eq:variance}
\Omega_{\mathrm{alloc}}(\blx)
=\frac{\Sigma_A(\blx)}{p_{\blx}^2}
+\frac{2}{p_{\blx}}\dot\nu_{\bth_0}(\blx)^\T C_A(\blx)
+2\dot\nu_{\bth_0}(\blx)^\T\Sigma_{\bth_0}\dot\nu_{\bth_0}(\blx).
\end{equation}
\end{theorem}

\section{Inference for subgroup treatment effects}

Focusing on precision medicine, this article addresses inference for subgroup-specific treatment effects. Extending this inference to an overall weighted effect requires joint asymptotic theory for estimators and proportions under adaptive randomization, which is beyond the present scope. For each predictive subgroup $\blx$, we adopt the potential outcome framework of Rubin~\cite{rubin1974}, with observed outcome
$$Y_i(\blx)=T_iY_{i1}(\blx)+(1-T_i)Y_{i0}(\blx).$$
We assume that the potential outcomes are generated as
\begin{equation}\label{eq:model}
  Y_{it}(\blx)=\mu_t(\blx)+\beta_{\blx}^{\T}\phi(\bz_i)
+\varepsilon_{t,i}(\blx),\qquad t=0,1.
\end{equation}
The subgroup average treatment
effect is then $\tau(\blx)=\mu_1(\blx)-\mu_0(\blx)$. The slope $\beta_{\blx}$ is shared between treatment arms within a
subgroup, but may vary across subgroups. For each treatment arm $t \in \{0,1\}$, the random errors $\varepsilon_{t,i}(\blx)$ are independent and identically distributed with zero mean and variance $\sigma_{t,\blx}^2$, and are independent of the covariates.

Define the realized allocation proportion and the difference-in-means estimator as
\[
\hat\pi_n(\blx)=\frac{N_{n,1}(\blx)}{N_n(\blx)},\qquad
\hat\tau_{\rm dim}(\blx)=\bar Y_{n1}(\blx)-\bar Y_{n0}(\blx),
\]
where $
\bar Y_{nt}(\blx)
=N_{n,t}(\blx)^{-1}
\sum_{i=1}^n\ind_{\{\bx_i=\blx,T_i=t\}}Y_i$
is the outcome sample mean in treatment arm $t, t\in\{0,1\}$ within subgroup
$\blx$. To study the estimator's asymptotic behavior, we first decompose
its error into outcome-error contributions and a prognostic
feature imbalance term. The following proposition provides
the starting point for inference under both CARA-CB and CARA-FB.

\begin{proposition}\label{p:exact}
Under our proposed CARA procedure and the outcome model \eqref{eq:model}, for $\blx \in \mx$, we have
{\small
\begin{equation}\label{eq:exactgeneral}
  \sqrt{N_n(\blx)}(\hat\tau_{\rm dim}(\blx)-\tau(\blx))
=\frac{\sum_i \ind_{\{\bx_i=\blx\}}T_i\varepsilon_{1,i}(\blx)}{\sqrt{N_n(\blx)}\hat\pi_n(\blx)}
-\frac{\sum_i \ind_{\{\bx_i=\blx\}}(1-T_i)\varepsilon_{0,i}(\blx)}{\sqrt{N_n(\blx)}(1-\hat\pi_n(\blx))}
+
\frac{\beta_{\blx}^{\T} \sum_i \ind_{\{\bx_i=\blx\}}(T_i-\hat\pi_n(\blx))\phi(\bz_i)}{\hat\pi_n(\blx)(1-\hat\pi_n(\blx)) \sqrt{N_n(\blx)}}.
\end{equation}}
\end{proposition}
The final term in \eqref{eq:exactgeneral} involves feature imbalance centered
at the realized allocation proportion $\hat\pi_n(\blx)$, whereas the design
controls $\bl_n(\blx)$, which is centered at the historical targets
$\rho_{\hat\bth_{i-1}}(\blx)$. These two centerings are not identical, and
whether the resulting discrepancy affects inference depends on which class of
CARA procedure generated the data. We treat CARA-CB and CARA-FB in turn. For CARA-CB, $\hat\pi_n(\blx)$ converges to $\rho_{\bth_0}(\blx)$ by Theorem~\ref{thm::cb}, so the final term of \eqref{eq:exactgeneral} vanishes asymptotically.

For CARA-CB, choose $\mathbf a$ such that
$\mathbf a^\T\phi(\bz)=1$ almost surely and fit, within each subgroup,
\[
Y_i=\tau(\blx)T_i+\gamma_{\blx}^{\T}\phi(\bz_i)+\varepsilon_i,
\qquad \bx_i=\blx,
\]
where $\gamma_{\blx}=\beta_{\blx}+\mu_0(\blx)\mathbf a$.
The intercept is absorbed into the feature coefficients to avoid redundancy. This parametrization has the same fitted values and residuals as the regression containing both an explicit intercept and $\phi(\bz_i)$. Let $\hat\varepsilon_i(\blx)$ denote the fitted residual and define $
\hat\sigma_{t,\blx}^2
=\frac{1}{N_{n,t}(\blx)}
\sum_{i=1}^n
\ind_{\{\bx_i=\blx,T_i=t\}}\hat\varepsilon_i(\blx)^2.$ We establish the following theorem.

\begin{theorem}[Asymptotic normality under CARA-CB]
\label{t:dim-cb}
Suppose the conditions of Theorem~\ref{thm::cb} hold, and $\Sigma_\phi=\tE\{\phi(\bz_i)\phi(\bz_i)^{\T}\}$ is positive
definite. Then for each subgroup $\blx$,
$\hat\tau_{\rm dim}(\blx)\ip\tau(\blx)$, and
\[
\sqrt{N_n(\blx)}\{\hat\tau_{\rm dim}(\blx)-\tau(\blx)\}
\id\mathcal N\{0,V_{\rm dim}^{\rm CB}(\blx)\},\quad
V_{\rm dim}^{\rm CB}(\blx)
=\frac{\sigma_{1,\blx}^2}{\rho_{\bth_0}(\blx)}
+\frac{\sigma_{0,\blx}^2}{1-\rho_{\bth_0}(\blx)},
\]
where $V_{\rm dim}^{\rm CB}(\blx)$ can be consistently estimated by $\hat\sigma_{1,\blx}^2/\hat\pi_n(\blx)
+\hat\sigma_{0,\blx}^2/\{1-\hat\pi_n(\blx)\}$.
\end{theorem}

Under CARA-FB, the realized allocation proportion converges instead to
$\nu_{\bth_0}(\blx)$, which in general differs from $\rho_{\bth_0}(\blx)$, and the imbalance vector no longer controls the treatment count directly. Consequently, the final term in \eqref{eq:exactgeneral}
need not be asymptotically negligible. When the realized
allocation limit differs from the target, a nonzero feature
mean can compromise the consistency of
$\hat\tau_{\rm dim}(\blx)$. We therefore impose the following
centering condition.

\begin{assumption}\label{a:feature}
The feature map used in the randomization satisfies
$\tE\{\phi(\bz_i)\}=0$.
\end{assumption}

Moreover, for CARA-FB, fit the following regression separately within each subgroup:
\begin{equation}\label{eq:ols}
Y_i=\mu_0(\blx)+\tau(\blx)T_i+
\beta_{\blx}^{\T}\phi(\bz_i)+\varepsilon_i,\qquad \bx_i=\blx.
\end{equation}
Let $\hat\beta_{\blx}$ be its OLS slope and $\hat \varepsilon_i(\blx)$ its fitted residual. Define $\hat\sigma_{t,\blx}^2 =N_{n,t}^{-1}(\blx)\sum_{i=1}^n\ind_{\{\bx_i=\blx,T_i=t\}}\hat \varepsilon_i(\blx)^2$,
$$\bar\phi_n(\blx)=\frac1{N_n(\blx)}\sum_{i=1}^n
\ind_{\{\bx_i=\blx\}}\phi(\bz_i),
\hat\Sigma_{\phi,n}(\blx)=\frac1{N_n(\blx)}\sum_{i=1}^n
\ind_{\{\bx_i=\blx\}}
\{\phi(\bz_i)-\bar\phi_n(\blx)\}
\{\phi(\bz_i)-\bar\phi_n(\blx)\}^{\T}.
$$
The proposed variance estimator for CARA-FB is
\begin{equation}
\hat V_{\rm dim}^{\rm FB}(\blx)
=\frac{\hat\sigma_{1,\blx}^2}{\hat\pi_n(\blx)}
+\frac{\hat\sigma_{0,\blx}^2}{1-\hat\pi_n(\blx)}+\left[\frac{\rho_{\hat\bth_n}(\blx)-\hat\pi_n(\blx)}
{\hat\pi_n(\blx)\{1-\hat\pi_n(\blx)\}}\right]^2
\hat\beta_{\blx}^{\T}\hat\Sigma_{\phi,n}(\blx)\hat\beta_{\blx}.
\label{eq:vest}
\end{equation}

\begin{theorem}[Asymptotic normality under CARA-FB]\label{t:dim}
Suppose the conditions of Theorem~\ref{thm:realized-const} and Assumption~\ref{a:feature} hold, and $\Sigma_\phi=\tE\{\phi(\bz_i)\phi(\bz_i)^{\T}\}$ is positive definite. Then, for each subgroup $\blx$, $\hat\tau_{\rm dim}(\blx)\ip\tau(\blx)$, and
\begin{equation}\label{eq:dimclt}
\sqrt{N_n(\blx)}\{\hat\tau_{\rm dim}(\blx)-\tau(\blx)\}
\id \mathcal N\{0,V_{\rm dim}^{\rm FB}(\blx)\},
\end{equation}
where
\begin{equation}
V_{\rm dim}^{\rm FB}(\blx)
=\frac{\sigma_{1,\blx}^2}{\nu_{\bth_0}(\blx)}
+\frac{\sigma_{0,\blx}^2}{1-\nu_{\bth_0}(\blx)}+\left[\frac{\rho_{\bth_0}(\blx)-\nu_{\bth_0}(\blx)}
{\nu_{\bth_0}(\blx)\{1-\nu_{\bth_0}(\blx)\}}\right]^2
\beta_{\blx}^{\T}\Sigma_\phi\beta_{\blx}.
\label{eq:dimvar}
\end{equation}
And the variance can be consistently estimated by $\hat V_{\rm dim}^{\rm FB}(\blx)$.
\end{theorem}

\section{Numerical studies}
We compare four randomization procedures: complete randomization (CR), general CARA with feature balance only (GR\_FB), general CARA with count balance (GR\_CB)
and ZMWH, with total sample sizes $n\in\{200,500,1000\}$ and $R=5,000$
independent replications for each configuration.
Let $T_i\in\{0,1\}$ denote treatment assignment,
$X_i\in\{0,1\}$ the predictive subgroup,
and $\bz_i=(Z_{i1},Z_{i2})^\T$ the prognostic covariates.

\subsection{Covariates and response models}
Subjects are independently generated before treatment assignment. The predictive
subgroup takes two values, $\bx_i\in\{0,1\}$, with $P(\bx_i=0)=P(\bx_i=1)=0.5$. The prognostic covariates satisfy $Z_{i1}\sim\mathcal N(0,1),Z_{i2}\sim U[-3,3],\bz_i=(Z_{i1},Z_{i2})^\T$.
They are mutually independent and independent of $\bx_i$.  For each subgroup $\blx$ and treatment $t\in\{0,1\}$, the potential outcomes are generated as
\begin{equation*}
Y_{it}(\blx)=\mu_t(\blx)+\beta_{\blx}^{\T}\bz_i
+\varepsilon_{t,i}(\blx).
\end{equation*}
All potential errors are independent standard normal variables, and the parameters are specified as follows, where $\Phi_{\mathrm N}$ is the standard normal distribution function.
\begin{center}
\begin{tabular}{cccccc}
\toprule
$\blx$ & $\mu_0(\blx)$ & $\mu_1(\blx)$ & $\beta_{\blx}^{\T}$
& $\tau(\blx)$ & $\rho_{\bth_0}(\blx)$\\
\midrule
0 & $0$ & $\Phi_{\mathrm N}^{-1}(1/3)$ & $(0.45,-0.35)$
& $-0.4307273$ & $0.4$\\
1 & $\Phi_{\mathrm N}^{-1}(1/3)$ & $0$ & $(-0.30,0.55)$
& $0.4307273$ & $0.6$\\
\bottomrule
\end{tabular}
\end{center}

\subsection{Randomization procedures}
The first 20 participants are assigned using complete randomization. Subsequent assignments use the following rules:
\begin{itemize}
\item CR: Assigns every subject to the treatment group with probability $0.5$, independently of previous outcomes and imbalance states.
\item GR\_FB: $\phi_{GR\_FB}(\bz)=(Z_1,Z_2)^\T$.
\item GR\_CB: $\phi_{GR\_CB}(\bz)=(1,Z_1,Z_2)^\T$.
\item ZMWH:  Let $A_1=\bm1_{\{Z_1>0\}}$, $A_2=\bm1_{\{Z_2>1\}}$,
and $B=1+2A_1+A_2\in\{1,2,3,4\}$ denote the joint stratum. The ZMWH feature map is
{\small\[
\phi_{ZMWH}(Z)=
\left(
\sqrt{w_o},\,
\underbrace{
\sqrt{w_{m1}}\bm1_{\{A_1=0\}},
\sqrt{w_{m1}}\bm1_{\{A_1=1\}},
\sqrt{w_{m2}}\bm1_{\{A_2=0\}},
\sqrt{w_{m2}}\bm1_{\{A_2=1\}}
}_{\text{marginal terms}},\,
\underbrace{
\sqrt{w_s}\bm1_{\{B=1\}},\ldots,
\sqrt{w_s}\bm1_{\{B=4\}}
}_{\text{within-stratum terms}}
\right)^\T,
\]}
where $w_o$, $w_{m1}$, $w_{m2}$, and $w_s$ correspond to the overall weight, the marginal covariate weights for $Z_1$ and $Z_2$, and the stratum weight. We set $w_o = 0.1$, $w_{m1} = w_{m2} = 0.2$, and $w_s = 0.5$.
\end{itemize}
In addition, the biased-coin probability $p$ is set to be $0.85$. All targets are truncated to $[0.2,0.8]$.

\subsection{Target allocation}
The target allocation function is
\begin{equation}
\rho_{\bth_0}(\blx)=
\frac{\Phi_{\mathrm N}(\mu_1(\blx))}
{\Phi_{\mathrm N}(\mu_0(\blx))+\Phi_{\mathrm N}(\mu_1(\blx))}.
\end{equation}
It equals $0.4$ for subgroup 0 and $0.6$ for subgroup 1. After observing the $i$-th patient, we fit a separate linear regression within each
subgroup and treatment arm:
$$
\bigl(\widehat\mu_{t,i}(\blx),
\widehat{\boldsymbol\beta}_{t,i}(\blx)\bigr)
=
\arg\min_{m,b}
\sum_{j=1}^i
\ind_{\{\bx_j=\blx\}}\ind_{\{T_j=t\}}
\bigl(Y_j-m-b^\T\bz_j\bigr)^2.
$$

\subsection{DIM estimator and variance estimation}
For each subgroup, the treatment effect estimator is $
\hat\tau_{\rm dim}(\blx)=\bar Y_{n1}(\blx)-\bar Y_{n0}(\blx).$
For comparison, we evaluate the CARA procedures using both the plug-in variance estimator and the classical two-sample t-test variance estimator, as the latter is known to be conservative in existing CAR literature \cite{shao2010theory,bugni2018inference,ma2022regression}. The $95\%$ confidence intervals are constructed as
$\hat\tau_{\rm dim}(\blx)\pm\Phi_{\mathrm N}^{-1}(0.975)
\widehat{\mathrm{SE}}(\blx)$, and we report their corresponding empirical coverage probabilities.

ZMWH belongs to CARA-CB because its balancing features span the constant function. In our
continuous-outcome simulation, however, the linear prognostic term is not constant within stratum $B$. The decomposition
\begin{equation}\label{eq:decomp}
  \beta_{\blx}^{\T}Z_i
=\tE(\beta_{\blx}^{\T}Z_i\mid B_i)
+\beta_{\blx}^{\T}\{Z_i-\tE(Z_i\mid B_i)\}
\end{equation}
separates the stratum
means from the remaining within-stratum variation. Since ZMWH uses
the current prognostic covariates only through $B_i$, the latter
term in \eqref{eq:decomp}, together with the outcome error, has conditional mean zero given the information used for assignment. The CARA-CB inference framework therefore extends by allowing stratum-specific residual variances. Accordingly, our ZMWH variance estimator uses residuals from separate treatment-by-stratum means, retaining both the outcome error variance and the within-stratum prognostic variance. We apply the finite-sample correction
$\hat\varepsilon_i^2/(1-h_{ii})^2$, where $h_{ii}$ is the
subgroup regression leverage for GR\_FB and GR\_CB, and the
reciprocal of the treatment-by-stratum sample size for ZMWH.

\subsection{Simulation results}
\begin{table}[H]
\centering
\caption{Means and standard deviations of imbalance vector norms under various randomization procedures}
\label{tab:imbalance}
\resizebox{\textwidth}{!}{%
\begin{tabular}{cccccccccccccc}
\toprule
Randomization & $n$ & \multicolumn{2}{c}{$\|\bl_{\mathrm{GR\_FB}}(0)\|$} & \multicolumn{2}{c}{$\|\bl_{\mathrm{GR\_FB}}(1)\|$} & \multicolumn{2}{c}{$\|\bl_{\mathrm{GR\_CB}}(0)\|$} & \multicolumn{2}{c}{$\|\bl_{\mathrm{GR\_CB}}(1)\|$} & \multicolumn{2}{c}{$\|\bl_{\mathrm{ZMWH}}(0)\|$} & \multicolumn{2}{c}{$\|\bl_{\mathrm{ZMWH}}(1)\|$} \\
\cline{3-14}
 & & mean & SD & mean & SD & mean & SD & mean & SD & mean & SD & mean & SD \\
\midrule
CR & 200 & 8.84 & 5.04 & 8.97 & 5.16 & 14.06 & 6.02 & 14.10 & 6.18 & 7.70 & 3.71 & 7.67 & 3.79 \\
 & 500 & 14.24 & 7.94 & 14.08 & 8.02 & 28.99 & 10.91 & 29.17 & 11.40 & 17.18 & 7.29 & 17.38 & 7.59 \\
 & 1000 & 20.00 & 11.23 & 19.85 & 11.05 & 53.82 & 16.95 & 53.95 & 16.91 & 33.69 & 11.58 & 33.87 & 11.49 \\
\addlinespace
GR\_CB & 200 & 1.40 & 0.84 & 1.42 & 0.84 & 1.81 & 1.00 & 1.82 & 0.99 & 2.51 & 1.02 & 2.50 & 1.01 \\
 & 500 & 1.39 & 0.83 & 1.40 & 0.82 & 1.76 & 0.92 & 1.77 & 0.92 & 3.83 & 1.56 & 3.80 & 1.59 \\
 & 1000 & 1.38 & 0.82 & 1.37 & 0.80 & 1.75 & 0.93 & 1.71 & 0.90 & 5.32 & 2.25 & 5.41 & 2.28 \\
\addlinespace
GR\_FB & 200 & 1.22 & 0.75 & 1.23 & 0.76 & 6.24 & 4.14 & 6.12 & 4.10 & 5.04 & 2.57 & 4.98 & 2.56 \\
 & 500 & 1.19 & 0.71 & 1.20 & 0.75 & 12.50 & 7.81 & 12.59 & 7.81 & 9.75 & 4.86 & 9.78 & 4.86 \\
 & 1000 & 1.20 & 0.74 & 1.22 & 0.74 & 23.10 & 12.29 & 23.41 & 12.68 & 17.25 & 7.72 & 17.49 & 8.01 \\
\addlinespace
ZMWH & 200 & 5.21 & 2.89 & 5.15 & 2.90 & 5.30 & 2.86 & 5.24 & 2.87 & 0.94 & 0.47 & 0.94 & 0.47 \\
 & 500 & 8.05 & 4.49 & 8.02 & 4.46 & 8.11 & 4.46 & 8.08 & 4.43 & 0.92 & 0.44 & 0.93 & 0.44 \\
 & 1000 & 11.41 & 6.28 & 11.13 & 6.15 & 11.45 & 6.25 & 11.17 & 6.13 & 0.90 & 0.42 & 0.91 & 0.42 \\
\bottomrule
\end{tabular}}
\end{table}

Table~\ref{tab:imbalance} reports the means and standard deviations
of imbalance vector norms under three feature maps.
Both subgroups exhibit similar patterns.
Under CR, all norms increase with sample size; the continuous-feature
norm grows at approximately a $\sqrt{n}$ scale, while count-related
components additionally reflect the discrepancy between equal
randomization and the estimated allocation targets.
Each adaptive procedure maintains stable imbalance
under its own feature map over the sample sizes considered.
However, the mean ZMWH norm under GR\_CB increases from about
$2.5$ to $5.3$--$5.4$, and the mean continuous-feature norm
under ZMWH increases from about $5.2$ to $11.1$--$11.4$.
Thus, balancing continuous-feature totals and categorical cells
provides different forms of imbalance control.
Compared with GR\_FB, including a constant feature in GR\_CB
substantially improves count-related balance, at the cost of
a modest increase in continuous-feature imbalance.

\begin{figure}[h]
  \centering
  \includegraphics[width=12cm]{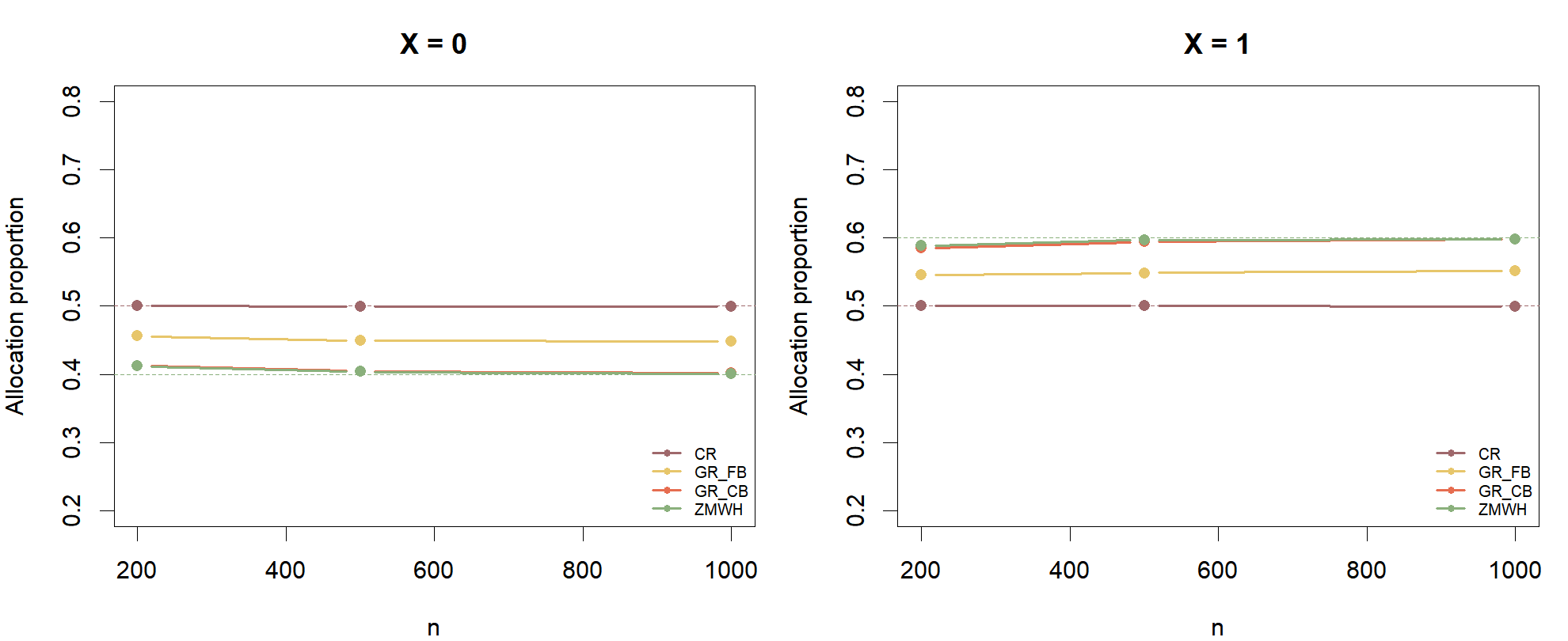}
  \caption{Mean realized allocation proportion in predictive subgroups across randomization methods and sample sizes.}\label{ratio}
\end{figure}

Figure~\ref{ratio} displays the mean empirical treatment allocation
proportions within the two predictive subgroups.
Solid lines show empirical proportions, while dashed lines mark
$0.5$ for CR and the specified targets $\rho_{\bth_0}(x)$ for the adaptive
procedures; the latter are not asserted allocation limits for GR\_FB.
CR remains close to $0.50$, whereas GR\_CB and ZMWH move closer to
$0.4$ for $X=0$ and $0.6$ for $X=1$, with nearly overlapping mean
allocation proportions.
The realized allocation proportions of GR\_FB are closer to equal allocation, at approximately
$0.45$ and $0.55$ when $n=1000$.
These finite-sample results are consistent with the role of a
constant feature in directly controlling treatment-count
deviations from the allocation targets.

\begin{figure}[h]
  \centering
  \includegraphics[width=12cm]{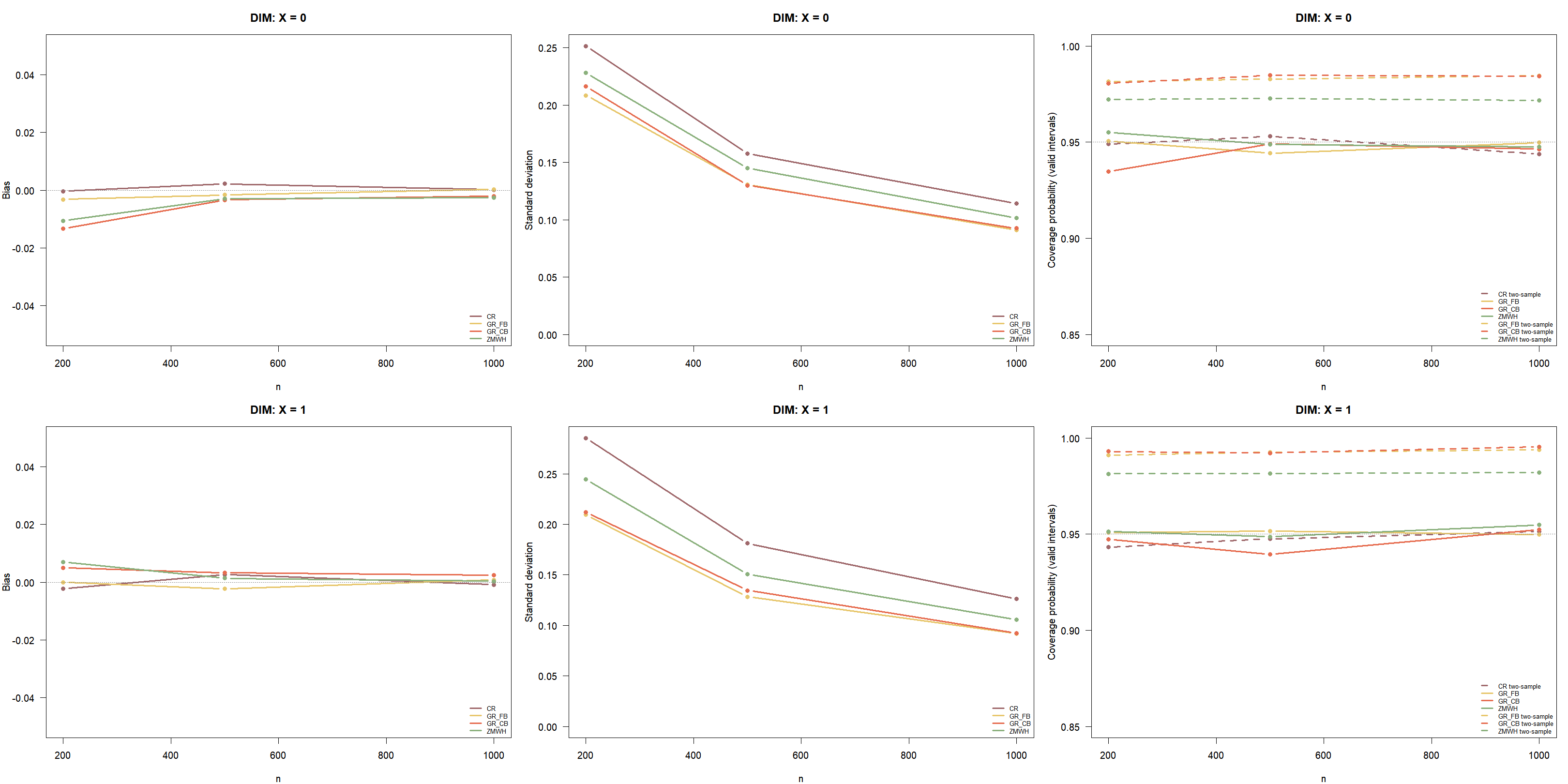}
  \caption{Bias, standard deviation, and coverage probabilities across randomization methods and sample sizes.}\label{bi:inf}
\end{figure}

Figure~\ref{bi:inf} compares the bias, empirical standard deviation,
and coverage probability of the subgroup-specific difference-in-means estimator.
Similar patterns emerge across the two subgroups.
Bias is small for all procedures, with the larger deviations under
GR\_CB and ZMWH at \(n=200\) diminishing as the sample size increases.
Empirical standard deviations decrease with sample size under every procedure, and are lower for the two GR methods than for CR and ZMWH, indicating an
efficiency benefit from directly balancing continuous prognostic features.
GR\_FB sometimes yields slightly smaller standard deviations than GR\_CB;
however, this comparison also reflects their different realized allocation proportions,
with GR\_FB allocating closer to \(1/2\), rather than solely differences in covariate balance.
The coverage probabilities indicate that the conventional variance estimator fails to
capture the variance reduction achieved through covariate balancing.
Conventional two-sample variances are suitable under CR but conservative under
the adaptive procedures, particularly the two GR methods, whose coverage is
approximately \(98\%\)--\(99\%\). The proposed variance estimator generally brings coverage close to $95\%$.
These results support combining continuous-feature balancing
with variance estimation that accounts for the randomization procedure.

\section{Concluding remarks}
In this paper, we studied the theoretical properties of the proposed CARA
family, which distinguishes the roles of predictive and prognostic covariates. Our results show that feature imbalance can remain bounded in probability when allocation targets are updated sequentially from accumulating outcomes, and the realized allocation
proportion admits consistency and asymptotic normality results. A central finding is that the relationship among target estimation, feature balance, and realized allocation proportion depends on the feature map. In the case where the linear span of the feature map contains a constant, which we call CARA with count balance (CARA-CB), the imbalance vector incorporates the treatment-count discrepancy relative to the target, and the realized
allocation proportion converges to the target itself, with an asymptotic variance twice that of the estimated target. In the other case, which we call CARA with feature balance only (CARA-FB), the limit is determined by the invariant distribution of the imbalance process and in general differs from the target. The feature map therefore determines more than which baseline characteristics are balanced; it also governs the long-run allocation behavior. We recommend CARA-CB for clinical trials in which adherence to prespecified subgroup allocation targets is a design objective, whereas CARA-FB is appropriate when prognostic balance alone is the primary objective.

The inferential results show how the relationship between the target and the
limit of the realized allocation enters subgroup treatment effect estimation.
Under a potential-outcome model with a shared slope, the subgroup
difference-in-means estimator is asymptotically normal under both classes of
procedures, with a consistent variance estimator. Under CARA-CB, the asymptotic variance carries no prognostic contribution. Under CARA-FB with centered features, the additional prognostic variance term is
proportional to both the squared target--limit discrepancy
and $\beta_{\blx}^{\T}\Sigma_\phi\beta_{\blx}$. For general outcome models, the
asymptotic variance is difficult to verify directly and requires additional
assumptions on the procedure and the data-generating mechanism.

The simulation results illustrate these distinctions. Each adaptive procedure
effectively controlled the imbalance associated with its own balancing
objective. Including a constant feature substantially improved treatment-count control
while retaining effective prognostic balance. The procedures balancing
continuous prognostic features achieved lower empirical standard deviations,
and the confidence intervals based on the proposed variance estimators
attained coverage close to the nominal level, whereas conventional two-sample
intervals were conservative under the adaptive procedures considered.

Several extensions merit further investigation. Future work could
develop treatment-effect inference under general outcome models
and extend the proposed framework to trials with multiple treatments
or delayed responses. Further evaluation across practical settings,
together with guidance on feature selection and implementation,
would broaden the applicability of the proposed CARA family to
clinical trials with heterogeneous treatment effects.





\begin{appendix}

\section{Proof of boundedness in probability}
\begin{proof}[Proof of Theorem~\ref{prop::bp}]
For $\blx\in\mx$, we consider the embedded process. Define $
n_k(\blx)=\inf\{n\geq1:N_n(\blx)=k\},\bl_k=\bl_{n_k(\blx)}(\blx)$. Let $\mathcal G_k=\mf_{n_k(\blx)}$ be the history along the $k$-th subgroup enrollment. The parameter estimate used at the corresponding enrollment is $\hat\bth_{n_k(\blx)-1}$. Let $
\rho_k=\rho_{\hat\bth_{n_k(\blx)-1}}(\blx),
\Phi_k=\phi(\bz_{n_k(\blx)}),
A_k=\{T_{n_k(\blx)}-\rho_k\}\Phi_k$. Then $\bl_k=\bl_{k-1}+A_k$. Their exponential moments are finite by the sub-Gaussian bound and $\|A_k\|\leq\|\Phi_k\|$.

For a current state $\bl$, define $
H_k=\Phi_k^\T\bl, \delta_k=2H_k+(1-2\rho_k)\|\Phi_k\|^2$. Every increment belongs to
$W_\phi=\operatorname{span}[\operatorname{supp}\{\phi(\bz)\}]$,
so $\bl_k\in W_\phi$. Conditional on $\bl_{k-1} = \bl$, with $\bl \neq 0$,
\begin{equation}\label{eq:radial-identity}
\tE\left(A_k^\T\frac{\bl}{\|\bl\|}\mid \bl_{k-1}=\bl\right)
=\frac1{\|\bl\|}\tE\bigl[\{g(\delta_k)-\rho_k\}H_k \mid \bl_{k-1}=\bl \bigr].
\end{equation}

Fix $L_0<\infty$ and let $B_{L_0}=L_0^2/2$. Define $
G_{L_0}=\{\|\Phi_k\|\leq L_0,\ |H_k|>B_{L_0}\}$. If $\|\Phi_k\|\leq L_0$ and $H_k>B_{L_0}$, then $\delta_k > 0$ and $g(\delta_k)-\rho_k\leq -a_g$. When $\|\Phi_k\|\leq L_0$ and $H_k<-B_{L_0}, \delta_k < 0$, then $g(\delta_k)-\rho_k\geq a_g$.
Consequently,
\begin{equation}\label{eq:good-region}
\{g(\delta_k)-\rho_k\}H_k\leq-a_g|H_k|
\quad\text{on }G_{L_0}.
\end{equation}
On $G_{L_0}^c$, $|g(\delta_k)-\rho_k|\leq1$. Therefore,
\begin{align}
\tE[\{g(\delta_k)-\rho_k\}H_k\mid \bl_{k-1}=\bl]\notag & \leq-a_g\tE(|H_k|\bm1_{G_{L_0}})
       +\tE(|H_k|\bm1_{G_{L_0}^c})\notag\\
&=-a_g\tE|H_k|+(1+a_g)\tE(|H_k|\bm1_{G_{L_0}^c})\notag\\
&\leq-a_g\tE|H_k|+(1+a_g)B_{L_0}
 +(1+a_g)\|\bl\|\tE\{\|\Phi_k\|\bm1_{\{\|\Phi_k\|>L_0\}}\}.
\label{eq:radial-bound}
\end{align}

We next establish a uniform positive lower bound from the definition of
$W_\phi$. Define
\[
c_\phi=\inf_{u\in W_\phi:\|u\|=1}
\tE\{|u^\T\phi(\bz)|\}.
\]
If $W_\phi = \{0\}$, we may take $c_\phi = 1$. Otherwise, suppose, to the contrary, that $c_\phi=0$. There then exists a sequence
of unit vectors $u_j\in W_\phi$ for which the expectation
above converges to zero. By compactness of the unit sphere in this
finite-dimensional space, a subsequence converges to a unit vector
$u\in W_\phi$. Fatou's lemma gives $\tE\{|u^\T\phi(\bz)|\}=0$.
Hence the distribution is concentrated on the closed hyperplane
$\{v:u^\T v=0\}$, so its support, and therefore its linear span
$W_\phi$, is orthogonal to $u$. This contradicts
$u\in W_\phi$ and $\|u\|=1$. Thus $c_\phi>0$. Consequently, for every nonzero
$\bl\in W_\phi$,
\begin{equation}\label{eq:cphi-bound}
\tE|H_k|=\|\bl\|\tE\left|\Phi_k^\T\frac{\bl}{\|\bl\|}\right|
\geq c_\phi\|\bl\|.
\end{equation}
The same inequality holds at $\bl=0$. Moreover, $\tE\|\Phi_k\|<\infty$ implies
$\tE\{\|\Phi_k\|\bm1_{\{\|\Phi_k\|>L_0\}}\}\to0$. Choose $L_0$ large enough such that
\begin{equation}\label{eq:tail-choice}
(1+a_g)\tE\{\|\Phi_k\|\bm1_{\{\|\Phi_k\|>L_0\}}\}
\leq \frac{a_gc_\phi}{4}.
\end{equation}
Substituting \eqref{eq:cphi-bound} and \eqref{eq:tail-choice} into
\eqref{eq:radial-identity}--\eqref{eq:radial-bound}, we have
\[
\tE\left(A_k^\T\frac{\bl}{\|\bl\|}\mid \bl_{k-1}=\bl\right)
\leq-\frac{3a_gc_\phi}{4}+\frac{(1+a_g)B_{L_0}}{\|\bl\|}.
\]
Hence, with $R_0=4(1+a_g)B_{L_0}/a_gc_\phi, \Delta=a_gc_\phi/2$, we obtain the uniform inward drift
\begin{equation}\label{eqn::inward_revised}
\tE\left(A_k^\T\frac{\bl}{\|\bl\|}\mid \bl_{k-1}=\bl\right)
\leq-\Delta,\qquad \|\bl\|>R_0.
\end{equation}

We next convert radial drift into drift of the norm. Since
$|T_{n_k(\blx)}-\rho_k|\leq1$, $\|A_k\|\leq\|\Phi_k\|$. For every $q>0$,
$qx\leq\lambda x^2+q^2/(4\lambda)$. Hence
\begin{equation}\label{eq:increment-mgf}
\sup_{k,\bl}\tE\{e^{q\|A_k\|}\mid \bl_{k-1}=\bl\}
\leq Ce^{q^2/(4\lambda)}<\infty.
\end{equation}
In particular, the family $\{\|A_k\|\}$ is uniformly integrable. Choose
$L_1$ large enough such that
\begin{equation}\label{eq:increment-tail}
\sup_{k,\bl}\tE\{\|A_k\|\bm1_{\{\|A_k\|>L_1\}}\mid
\bl_{k-1}=\bl\}\leq\Delta/8.
\end{equation}

Let $r=\|\bl\|$, $u=\bl/r$, and
$D(\bl,A)=\|\bl+A\|-\|\bl\|$. If $r\geq2L_1$ and $\|A\|\leq L_1$,
Taylor's formula applied to $f(t)=\|\bl+tA\|$ gives
\begin{align*}
D(\bl,A)
&=u^\T A+\int_0^1(1-t)
\left\{\frac{\|A\|^2}{\|\bl+tA\|}
-\frac{((\bl+tA)^\T A)^2}{\|\bl+tA\|^3}\right\}\,dt\\
&\leq u^\T A+\int_0^1(1-t)\frac{\|A\|^2}{r-t\|A\|}\,dt
\leq u^\T A+\frac{L_1^2}{r}.
\end{align*}
Also, $|D(\bl,A)|\leq\|A\|$. From \eqref{eqn::inward_revised} and
\eqref{eq:increment-tail}, $
\tE\{u^\T A_k\bm1_{\{\|A_k\|\leq L_1\}}\mid \bl_{k-1}=\bl\}
\leq-\Delta+\Delta/8=-7\Delta/8$. Therefore, for
$R=\max\{R_0,2L_1,4L_1^2/\Delta\}$ and $\|\bl\|>R$,
\begin{align}
\tE\{D(\bl,A_k)\mid \bl_{k-1}=\bl\}
&\leq-\frac{7\Delta}{8}+\frac{L_1^2}{r}
 +\tE\{\|A_k\|\bm1_{\{\|A_k\|>L_1\}}\mid \bl_{k-1}=\bl\}\notag\\
&\leq-\frac{7\Delta}{8}+\frac{\Delta}{4}+\frac{\Delta}{8}
=-\frac{\Delta}{2}.
\label{eq:norm-drift}
\end{align}

It remains to prove the exponential Lyapunov inequality. Fix $s_0>0$. For $0<s\leq s_0$, the elementary inequality
$|e^{sx}-1-sx|\leq s^2x^2e^{s|x|}/2$ and $|D(\bl,A_k)|\leq\|A_k\|$ imply
\begin{equation}
\left|\frac{\tE\{e^{sD(\bl,A_k)}\mid \bl_{k-1}=\bl\}-1}{s}
-\tE\{D(\bl,A_k)\mid \bl_{k-1}=\bl\}\right| \leq\frac{s}{2}\tE\{\|A_k\|^2e^{s_0\|A_k\|}\mid
\bl_{k-1}=\bl\}.
\label{eq:mgf-remainder}
\end{equation}
By completing the square and maximizing $y e^{-\lambda y/2}$, we have
\[
x^2e^{s_0x}
\leq e^{s_0^2/(2\lambda)}x^2e^{\lambda x^2/2}
\leq \frac{2}{e\lambda}e^{s_0^2/(2\lambda)}e^{\lambda x^2},
\qquad x\geq0.
\]
Together with $\|A_k\|\leq\|\Phi_k\|$ and
Assumption~\ref{assum::subgaussian}, this bounds the last conditional
expectation in \eqref{eq:mgf-remainder} by a finite constant $K_{s_0}$,
uniformly in $k$ and $\bl$. Choose $s\in(0,s_0]$ such that
$sK_{s_0}/2\leq\Delta/4$ and $s\Delta/4<1$. Combining
\eqref{eq:norm-drift} and \eqref{eq:mgf-remainder} yields $
\tE\{e^{sD(\bl,A_k)}\mid \bl_{k-1}=\bl\}
\leq1-s\Delta/4=: \beta<1$ for $\|\bl\|>R$.
With $V(\bl)=e^{s\|\bl\|}$, this gives
\[
\tE\{V(\bl_k)\mid \bl_{k-1}=\bl\}\leq\beta V(\bl),
\qquad \|\bl\|>R.
\]
If $\|\bl\|\leq R$, \eqref{eq:increment-mgf} gives
\[
\tE\{V(\bl_k)\mid \bl_{k-1}=\bl\}
\leq e^{sR}\tE e^{s\|A_k\|}
\leq Ce^{sR+s^2/(4\lambda)}=:b.
\]
Consequently,
\[
\tE\{V(\bl_k)\mid\bl_{k-1}\}
\leq\beta V(\bl_{k-1})+b.
\]
Then, iteration yields
\[
\tE V(\bl_k)\leq\beta^{k-k_0+1}\tE V(\bl_{k_0-1})
+\frac{b}{1-\beta}.
\]
The finitely many initialization moments are finite, so, for some $C_V<\infty$,
\[
\sup_{k\geq0}\tE V(\bl_k)\leq C_V,\qquad
\sup_{k\geq0}P(\|\bl_k\|>M)\leq C_Ve^{-sM}\to0.
\]
Thus $\|\bl_k\|=O_p(1)$ uniformly in the subgroup index $k$.
To return to the full-trial process, note that
$\bl_n(\blx)=\bl_{N_n(\blx)}$. Conditional on $\mf_n$ and $\bx_{n+1}=\blx$, the current
imbalance and estimated target are fixed, and the preceding
one-step drift calculation applies with the same constants
$\beta$ and $b$, uniformly over all admissible target values.
If $\bx_{n+1}\ne\blx$, the subgroup imbalance remains unchanged.
Since $P(\bx_{n+1}=\blx\mid\mf_n)=p_{\blx}$, we obtain
\[
\tE\{V(\bl_{n+1}(\blx))\mid\mf_n\}
\leq
\{1-p_{\blx}(1-\beta)\}V(\bl_n(\blx))+p_{\blx}b.
\]
The coefficient is strictly less than one. Iteration, together with the
finite initialization moments, gives
$\sup_{n\geq0}\tE V(\bl_n(\blx))<\infty$ and therefore
$\|\bl_n(\blx)\|=O_p(1)$. Since $\mx$ is finite, we have $\max_{\blx \in \mx} \|\bl_n(\blx)\|=O_p(1)$.
\end{proof}

\section{Proofs of consistency}
\subsection{Proof of Proposition~\ref{prop::consistency}}
\begin{proof}
Denote
$$\tilde{\bpsi}_i = \sum_{\blx\in\mx}\bm1_{\{\bx_i=\blx\}}
\left\{
T_i\bpsi_1(W_i,\blx)
+(1-T_i)\bpsi_0(W_i,\blx)
\right\}.$$
By Assumption~\ref{assum::ind}, the conditional centering of $\bpsi_t$, and the law of iterated expectations, it follows that $\tilde{\bpsi}_i$ is a martingale difference. Let $W_i(t)=(Y_i(t),t,\bx_i,\bz_i)$ and define $
H_i^2
=\sum_{\blx\in\mx}\bm1_{\{\bx_i=\blx\}}\{\|\bpsi_1(W_i(1),\blx)\|^2 + \|\bpsi_0(W_i(0),\blx)\|^2\}$. Then $\|\tilde{\bpsi}_i\|\le H_i$, where the $H_i$ are
i.i.d. and independent of $\mf_{i-1}$.
By Assumption~\ref{assum::ind} and the lower bound $q>0$
on treatment assignment probabilities, outside the finite
initialization, we have
\[
q\,\tE H_i^2
\le
\sum_{\blx\in\mx} \Big\{
\tE\!\left[
\bm1_{\{\bx_i=\blx,T_i=1\}}
\|\bpsi_1(W_i,\blx)\|^2
\right] + \tE\!\left[
\bm1_{\{\bx_i=\blx,T_i=0\}}
\|\bpsi_0(W_i,\blx)\|^2
\right]\Big\}
<\infty.
\]
Thus the martingale differences $\tilde{\bpsi}_i$ admit
an i.i.d. square integrable envelope. Let $\bm{\Psi}_n = \sum_{i=1}^n \tilde{\bpsi}_i$. Then $\{\bm{\Psi}_n\}$ is a martingale sequence, and $\|\bm{\Psi}_n\| = O(\sqrt{n})$ in $L_2$. According to the law of the iterated logarithm for martingales, we have $\bm{\Psi}_n = O(\sqrt{n \log \log n})$ a.s. Together with Assumption~\ref{assum::martingale-rep}, we obtain
$$\hat{\bth}_n - \bth_0 = O\Big(\sqrt{\log\log n/n}\Big) \qquad \text{a.s.}$$
Continuity of $\rho_{\bth}(\blx)$ at $\bth_0$ yields $\rho_{\hat{\bth}_n}(\blx) \to \rho_{\bth_0}(\blx)$ a.s.
\end{proof}

\subsection{Proof of Theorem~\ref{thm::cb}}
\begin{proof}
For $\blx\in\mx$, the proof of Theorem~\ref{prop::bp} gives constants
$s>0$ and $C<\infty$ such that $\sup_{n\geq0}\tE\exp\{s\|\bl_n(\blx)\|\}\leq C$.
Consequently, for every $\delta>0$, Markov's inequality gives $
\sum_{n=1}^{\infty}P\{\|\bl_n(\blx)\|>\delta n\}
\leq C\sum_{n=1}^{\infty}e^{-s\delta n}<\infty$.
Applying the Borel--Cantelli lemma yields
\begin{equation}\label{eq:cb-sublinear-imbalance}
\frac{\|\bl_n(\blx)\|}{n}\to0\qquad\text{a.s.}
\end{equation}
Also, by Assumption~\ref{assum::ind} and the strong law of large numbers,
$$
\frac{N_n(\blx)}n
=\frac1n\sum_{i=1}^n\ind_{\{\bx_i=\blx\}}
\to p_{\blx}>0\qquad\text{a.s.}
$$
In particular, $N_n(\blx)>0$ almost surely as $n \to \infty$. Choose $\mathbf a$ such that $\mathbf a^\T\phi(\bz)=1$ almost surely.
On a probability-one event, this identity holds for every participant,
so the definition of the adaptive imbalance vector gives
\[
\mathbf a^\T\bl_n(\blx)
=N_{n,1}(\blx)-\sum_{i=1}^n\ind_{\{\bx_i=\blx\}}
\rho_{\hat\bth_{i-1}}(\blx).
\]
Hence, whenever $N_n(\blx)>0$,
\begin{equation*}
\frac{N_{n,1}(\blx)}{N_n(\blx)}-\rho_{\bth_0}(\blx)
=\frac{\mathbf a^\T\bl_n(\blx)}{N_n(\blx)}+\frac1{N_n(\blx)}\sum_{i=1}^n\ind_{\{\bx_i=\blx\}}
\{\rho_{\hat\bth_{i-1}}(\blx)-\rho_{\bth_0}(\blx)\}.
\end{equation*}
The first term converges to zero almost surely by
\eqref{eq:cb-sublinear-imbalance} and $N_n(\blx)/n\to p_{\blx}>0$.
For the second term, Proposition~\ref{prop::consistency} implies
\[
\left|\frac1{N_n(\blx)}\sum_{i=1}^n\ind_{\{\bx_i=\blx\}}
\{\rho_{\hat\bth_{i-1}}(\blx)-\rho_{\bth_0}(\blx)\}\right|
\leq\frac n{N_n(\blx)}\frac1n\sum_{i=1}^n
\left|\rho_{\hat\bth_{i-1}}(\blx)-\rho_{\bth_0}(\blx)\right|
\to0\qquad\text{a.s.}
\]
The finitely many initialization terms do not affect these limits. Hence the proof is complete.
\end{proof}

\subsection{Proof of Proposition~\ref{prop:lk}}
\begin{proof}
For the fixed transition kernel, we first introduce an auxiliary kernel that counts only enrollments
in the chosen subgroup.
To define the transition kernels, let $l\in W_\phi$ denote a possible
current value of the subgroup imbalance vector $\bl(\blx)$, and let
$B\in\mathcal B(W_\phi)$ be an arbitrary Borel subset of $W_\phi$, where
$\mathcal B(W_\phi)$ is the Borel sigma-algebra of $W_\phi$.
Thus $l$ is the starting state, while $B$ is the set in which we ask
whether the next state lies. Write $\ind_B(u)=1$ if $u\in B$ and
$\ind_B(u)=0$ otherwise. The allocation probability for the fixed parameter is
\[
\omega_{\bth_0}(l,\blx,\blz)
=g\{2\phi(\blz)^\T l+(1-2\rho_{\bth_0}(\blx))\|\phi(\blz)\|^2\},
\]
as defined in \eqref{eq:omega-definition}. Conditional on a new enrollment in subgroup $\blx$, the next imbalance
state is $l+(1-\rho_{\bth_0}(\blx))\phi(\bz)$ under treatment $1$ and $l-\rho_{\bth_0}(\blx)\phi(\bz)$ under treatment
$0$. Let $\widetilde P_{\bth_0,\blx}(l,B)$ denote the probability that
this next subgroup state belongs to $B$, starting from $l$.
Let $P_{\bth_0,\blx}(l,B)$ denote the corresponding probability after
one enrollment in the full trial, which may instead leave the subgroup
state unchanged. Throughout the proofs, we will use the following fixed transition kernels:
\begin{equation}\label{eq:embedded-fixed-kernel}
\widetilde P_{\bth_0,\blx}(l,B)
=\tE\bigl[\omega_{\bth_0}(l,\blx,\bz)\ind_B\{l+(1-\rho_{\bth_0}(\blx))\phi(\bz)\}
+\{1-\omega_{\bth_0}(l,\blx,\bz)\}\ind_B(l-\rho_{\bth_0}(\blx)\phi(\bz))\bigr],
\end{equation}
\begin{equation}\label{eq:fixed-kernel}
P_{\bth_0,\blx}(l,B)
=(1-p_{\blx})\ind_B(l)+p_{\blx}\widetilde P_{\bth_0,\blx}(l,B).
\end{equation}

Let $H(l,B)=\int\ind_B(l+v)h(v)\,dv$ be the translation-invariant
reference kernel. We first establish irreducibility and a small-set minorization, which will supply the drift condition's companion hypothesis for the Harris theorem below. Iterating the positive-kernel inequality
$\widetilde P_{\bth_0,\blx}^{n_c}\geq\eta H$ gives
\begin{equation}\label{eq:multilower}
\widetilde P_{\bth_0,\blx}^{n_cm}(l,B)\geq\eta^m\int_Bh^{*m}(y-l)\,dy,
\qquad
P_{\bth_0,\blx}^{n_cm}(l,B)\geq(p_{\blx}^{n_c}\eta)^m\int_Bh^{*m}(y-l)\,dy.
\end{equation}

Fix an initial state $l\in W_\phi$. For any Borel set $B$ with $\lambda_{W_\phi}(B)>0$, choose $R_B<\infty$
such that $\lambda_{W_\phi}(B\cap\{\|y\|\leq R_B\})>0$. On this intersection, $\|y-l\|\leq R_B+\|l\|$.
Lemmas~\ref{l:reference}--\ref{l:convolution} and
\eqref{eq:multilower} therefore imply
\[
\widetilde P_{\bth_0,\blx}^{n_cm}(l,B)>0,\qquad P_{\bth_0,\blx}^{n_cm}(l,B)>0
\quad\text{for every sufficiently large block count }m.
\]
Hence $P_{\bth_0,\blx}$ is $\lambda_{W_\phi}$-irreducible. Next, let $C\subseteq\{\|l\|\leq R_C\}$ be a bounded Borel set,
and choose a fixed ball $D_0=\{\|y\|\leq1\}$ with positive volume.
For $l\in C$ and $y\in D_0$, $\|y-l\|\leq R_C+1$. Let
$\mathcal U_{D_0}(B)=\lambda_{W_\phi}(B\cap D_0)/\lambda_{W_\phi}(D_0)$. Apply Lemma~\ref{l:convolution} with $D=R_C+1$,
and let $c_{R_C+1}>0$ and $m_{R_C+1}$ be the
corresponding constants. Then, for every integer \(m\ge m_{R_C+1}\), \eqref{eq:multilower} gives
\begin{align}
\widetilde P_{\bth_0,\blx}^{n_cm}(l,B)&\geq\eta^m c_{R_C+1}m^{-\dim W_\phi/2}
                   \lambda_{W_\phi}(D_0)\mathcal U_{D_0}(B),\notag\\
P_{\bth_0,\blx}^{n_cm}(l,B)&\geq(p_{\blx}^{n_c}\eta)^m c_{R_C+1}m^{-\dim W_\phi/2}
                   \lambda_{W_\phi}(D_0)\mathcal U_{D_0}(B),
\qquad l\in C.\label{eq:small}
\end{align}
Decreasing the displayed positive constants to be less than
one gives the small-set minorization. In particular, every bounded
set is small, which also makes it petite by choosing the sampling distribution concentrated at time $n_cm$. The minorization is available at all sufficiently large multiples of $n_c$.

By the proof of the boundedness of the imbalance vector, fixing the target at $\rho_{\bth_0}(\blx)$ gives $\exists \ s>0$, $\beta\in(0,1)$, $b<\infty$, and $R_0<\infty$ such that,
for $V(l)=e^{s\|l\|}$ and $C=\{l\in W_\phi:\|l\|\leq R_0\}$,
\begin{equation}\label{eq:Kdrift}
\widetilde P_{\bth_0,\blx}V(l)
\leq\beta V(l)+b\ind_C(l),\qquad l\in W_\phi.
\end{equation}
Hence
\begin{equation}\label{eq:Pdrift}
P_{\bth_0,\blx}V(l)\leq\{1-p_{\blx}(1-\beta)\}V(l)+p_{\blx}b\ind_C(l),\qquad l\in W_\phi.
\end{equation}
Since $p_{\blx}>0$, the coefficient of $V$ is strictly less than one. The set $C$ is small by \eqref{eq:small}.

We have now verified the two conditions of the geometric Harris theorem:
a drift condition (\eqref{eq:Pdrift}) and a small set ($C$, by
\eqref{eq:small}). We first apply the theorem to the transition kernel $P^m$ of the $m$-skeleton, then upgrade the resulting rate to every $n$. For a signed measure $\zeta$, write $\|\zeta\|_V=\sup_{|h|\leq V}|\zeta(h)|$, where the supremum is over measurable functions $h$. We first prove the assertion directly for $P_{\bth_0,\blx}$.
To obtain a drift condition for the $m$-step kernel itself, iteration of \eqref{eq:Pdrift}, using $\ind_C\leq1$, gives
\begin{equation}\label{eq:skeletondrift}
P_{\bth_0,\blx}^mV
\leq\{1-p_{\blx}(1-\beta)\}^mV
+\frac{b}{1-\beta}\bigl[1-\{1-p_{\blx}(1-\beta)\}^m\bigr].
\end{equation}
Choose $L>\max\{1,2b/(1-\beta)\}$. The sublevel set
$\{l:V(l)\leq L\}$ is a bounded ball. By \eqref{eq:small}, choose an
integer $m$ that is a sufficiently large multiple of $n_c$ so that
$P_{\bth_0,\blx}^m$ admits a positive minorization on this ball.
Here $m$ denotes the number of original steps.
The ratio of the additive drift constant in \eqref{eq:skeletondrift}
to one minus its drift coefficient is $b/(1-\beta)$, independently of the step size. The Harris theorem~\cite{HM} therefore gives a unique invariant
probability $\mu_{\bth_0,\blx}$ for $P_{\bth_0,\blx}^m$, with
$\mu_{\bth_0,\blx}(V)<\infty$, and constants
$C_m<\infty$, $\gamma_m\in(0,1)$ such that
\[
\|P_{\bth_0,\blx}^{mj}(l,\cdot)-\mu_{\bth_0,\blx}\|_V
\leq C_m\gamma_m^jV(l).
\]
Commutation shows that $\mu_{\bth_0,\blx}P_{\bth_0,\blx}$ is also an
invariant probability for $P_{\bth_0,\blx}^m$. Uniqueness implies
$\mu_{\bth_0,\blx}P_{\bth_0,\blx}=\mu_{\bth_0,\blx}$.
Every invariant probability for $P_{\bth_0,\blx}$ is invariant for its
$m$-step kernel, so it equals $\mu_{\bth_0,\blx}$. The Harris theorem gives convergence only along the $m$-skeleton $j\mapsto P^{mj}$; we now extend this to a rate in every $n$ by
bounding the $m$-step drift's effect over the leftover $a<m$ steps.
For $n=jm+a$, $0\leq a<m$, \eqref{eq:skeletondrift} and $V\geq1$ give $
P_{\bth_0,\blx}^aV\leq\left(1+\frac b{1-\beta}\right)V$. Consequently,
$$
\|P_{\bth_0,\blx}^n(l,\cdot)-\mu_{\bth_0,\blx}\|_V \leq\left(1+\frac b{1-\beta}\right)
\|P_{\bth_0,\blx}^{mj}(l,\cdot)-\mu_{\bth_0,\blx}\|_V \leq\left(1+\frac b{1-\beta}\right)C_m\gamma_m^jV(l).
$$
Absorbing the finitely many remainders into the constant yields
\eqref{eq:geo} with rate $\gamma_m^{1/m}<1$.
The same argument applies directly to $\widetilde P_{\bth_0,\blx}$:
\eqref{eq:Kdrift} yields
\[
\widetilde P_{\bth_0,\blx}^mV
\leq\beta^mV+\frac b{1-\beta}(1-\beta^m),
\]
and \eqref{eq:small} supplies the required minorization on the same
sublevel ball. It therefore also has a unique invariant probability
with finite $V$-moment and geometric convergence from any initial state.

Because $p_{\blx}>0, \ \mu P_{\bth_0,\blx}=\mu \Longleftrightarrow \mu \widetilde P_{\bth_0,\blx}=\mu$
for any probability measure $\mu$. Denote the common
unique probability by $\mu_{\bth_0,\blx}$. In particular, there exist $C<\infty$ and $\gamma\in(0,1)$ such that
\begin{equation}\label{eq:geo}
\|P_{\bth_0,\blx}^n(l,\cdot)-\mu_{\bth_0,\blx}\|_V
\leq C\gamma^n V(l),\qquad l\in W_\phi,\ n\geq0.
\end{equation}

It remains to prove the absolute continuity and equivalence
of $\mu_{\bth_0,\blx}$ with respect to $\lambda_{W_\phi}$,
and the aperiodicity of both transition kernels. We begin with the absolute continuity. The one-step transition $\widetilde P_{\bth_0,\blx}(l,\cdot)$ preserves
absolute continuity of an input measure. If $\lambda_{W_\phi}(B)=0$,
then for each fixed $v$ both translates $B-(1-\rho_{\bth_0}(\blx))v$ and $B+\rho_{\bth_0}(\blx)v$ are
Lebesgue-null. For a finite measure $\zeta\ll\lambda_{W_\phi}$, Tonelli's
theorem applied to \eqref{eq:embedded-fixed-kernel}, with allocation weights at most one, gives $(\zeta \widetilde P_{\bth_0,\blx})(B)=0$. The same holds for $\widetilde P_{\bth_0,\blx}^{n_c}$.
By \eqref{eq:lower}, write $
\widetilde P_{\bth_0,\blx}^{n_c}=\eta H+(1-\eta)R$
with $R$ being a Markov kernel. The kernel $H$ maps every finite input measure
to an absolutely continuous measure. Also, $R$ preserves absolute
continuity, since $(1-\eta)\zeta R\leq\zeta \widetilde P_{\bth_0,\blx}^{n_c}$ for
$\zeta\ll\lambda_{W_\phi}$. In the Lebesgue decomposition
$\mu_{\bth_0,\blx}=\mu_{\rm ac}+\mu_{\rm s}$, let
$a=\mu_{\rm s}(W_\phi)$. Invariance for $\widetilde P_{\bth_0,\blx}^{n_c}$ shows that the singular
mass on the right of
\[
\mu_{\bth_0,\blx}=\eta\mu_{\bth_0,\blx}H
+(1-\eta)\mu_{\rm ac}R+(1-\eta)\mu_{\rm s}R
\]
is at most $(1-\eta)a$. Thus $a\leq(1-\eta)a$, forcing $a=0$.
This proves $\mu_{\bth_0,\blx}\ll\lambda_{W_\phi}$. We next show the reverse containment, which together with the above result gives equivalence and full support. Conversely, if $\lambda_{W_\phi}(B)>0$
but $\mu_{\bth_0,\blx}(B)=0$, invariance would give
\[
\int P_{\bth_0,\blx}^n(l,B)\,\mu_{\bth_0,\blx}(dl)=0\quad\text{for every }n\geq1.
\]
Outside a single $\mu_{\bth_0,\blx}$-null set this forces
$P_{\bth_0,\blx}^n(l,B)=0$ for every $n$, contradicting the irreducibility established
above for every $l$. Thus $\lambda_{W_\phi}\ll\mu_{\bth_0,\blx}$, proving
equivalence and full support. Finally, we verify aperiodicity by contradiction. If either irreducible kernel had period $d\geq2$, its cyclic
decomposition would have disjoint sets $D_0,\ldots,D_{d-1}$ with
$\mu_{\bth_0,\blx}(D_j)=1/d$, and transitions would move from $D_j$ to
$D_{j+1\bmod d}$ almost surely. Starting at a state in this
decomposition where these transition identities hold, the probability
of the appropriate cyclic set after $n$ steps is one, whereas its
stationary probability is $1/d$. The total variation distance could
therefore not tend to zero. This contradicts the $V$-norm convergence in
\eqref{eq:geo} for $P_{\bth_0,\blx}$ and the analogous
convergence established above for
$\widetilde P_{\bth_0,\blx}$, since $V\geq1$ implies
convergence in total variation. Hence both kernels are aperiodic.

The argument above only uses $\rho_{\bth_0}(\blx)\in[\varepsilon,1-\varepsilon]$. So it applies to any $\bth\in\Theta$ satisfying this bound, giving a unique invariant probability $\mu_{\bth,\blx}$ for $P_{\bth,\blx}$.
\end{proof}

\subsection{Proof of Theorem~\ref{thm:realized-const}}
\begin{proof}
For simplicity, we write $l$ for the imbalance vector $\bl$.
We first obtain almost-sure tightness of the occupation measures from
the exponential drift bound. We then identify every subsequential limit
on a common probability-one event. Because the allocation rule is
discontinuous, we retain its value as an additional coordinate and first
establish invariance for a kernel with an unspecified boundary rule.
Lemma~\ref{l:smoothing} makes the state marginal absolutely continuous; this removes the nonzero-feature boundary and allows us to identify the
limit using Proposition~\ref{prop:lk}. Finally, a bounded martingale
strong law transfers the occupation limit to the treatment counts.

For identifying the occupation limit, define
\[
D(\bl,r,v)=2v^\T \bl+(1-2r)\|v\|^2,\qquad
\mathcal B_r=\{(\bl,v):v\ne0,\ D(\bl,r,v)=0\}.
\]
Write $a_r(l,v)=g\{D(l,r,v)\}$ for the allocation rule at target $r$.
For each fixed $v\ne0$, the zero set of $D(\cdot,r,v)$ is an affine
hyperplane in $W_\phi$ and hence is $\lambda_{W_\phi}$-null. Consequently, Tonelli's
theorem gives, for every probability measure $\zeta\ll\lambda_{W_\phi}$,
\begin{equation}\label{eq:boundary-product}
(\zeta\otimes\Gamma_\phi)(\mathcal B_r)=0.
\end{equation}
This applies even when the feature law itself is singular. Thus Lemma~\ref{l:smoothing} and \eqref{eq:boundary-product} will identify the boundary rule without assuming that the feature distribution itself has a density.

For a point $u$ in any state or product space used below, let
$\delta_u$ denote the Dirac probability measure at $u$, defined by
$\delta_u(B)=\ind_B(u)$ for every Borel set $B$ of that space.
Define the empirical occupation measure $
\mathcal M_{n,\blx}=\frac1n\sum_{i=1}^n\delta_{\bl_{i-1}(\blx)}.$
It records the fraction of pre-enrollment subgroup states in each
Borel set, counting every full-trial enrollment, including those
outside the subgroup for which the state is unchanged. We prove
\begin{equation}\label{eq:occupation}
\mathcal M_{n,\blx}\Rightarrow\mu_{\bth_0,\blx}
\qquad\text{a.s.}
\end{equation}
as an intermediate step, where $\Rightarrow$ denotes weak convergence
of probability measures along each sample path.

Fix $\blx\in\mx$ and index the adaptive process by successive enrollments in the full trial throughout. We absorb the
finite initialization into the initial state and relabel indices, since it only changes bounded time averages by $O(n^{-1})$. On the Polish space
$\mathcal E=W_\phi\times[\varepsilon,1-\varepsilon]\times W_\phi\times[q,p]$,
with coordinates $(l,r,v,a)$, where $v$ is a new feature, define the random probability measure
\begin{equation}\label{eq:augmented}
\mathcal Q_n(dl,dr,dv,da)
=\frac1n\sum_{i=1}^n
\delta_{(\bl_{i-1}(\blx),\rho_{\hat\bth_{i-1}}(\blx))}(dl,dr)\,
\Gamma_\phi(dv)\,\delta_{a_{\rho_{\hat\bth_{i-1}}(\blx)}(\bl_{i-1}(\blx),v)}(da).
\end{equation}
Its $l$-marginal is $\mathcal M_{n,\blx}$, and its $(l,r,v)$-marginal is
\begin{equation}\label{eq:product-n}
\mathcal R_n(dl,dr)\,\Gamma_\phi(dv),\qquad
\mathcal R_n=\frac1n\sum_{i=1}^n\delta_{(\bl_{i-1}(\blx),\rho_{\hat\bth_{i-1}}(\blx))}.
\end{equation}

With the augmented measure $\mathcal Q_n$, we now establish the pathwise tightness. The proof of
Theorem~\ref{prop::bp} gives $\exists \ s>0$, $a_{\blx}\in(0,1)$ and
$b_{\blx}<\infty$ such that, with $V(l)=e^{s\|l\|}$,
\[
\tE[V\{\bl_i(\blx)\}\mid\mf_{i-1}]
\leq a_{\blx}V\{\bl_{i-1}(\blx)\}+b_{\blx},
\qquad \sup_i\tE V\{\bl_i(\blx)\}<\infty.
\]
Let $U(l)=V(l)^{1/2}$. Jensen's inequality gives $
\tE[U\{\bl_i(\blx)\}\mid\mf_{i-1}]
\leq\sqrt{a_{\blx}}U\{\bl_{i-1}(\blx)\}+\sqrt{b_{\blx}}$. The martingale differences
$$
D_i^U=U\{\bl_i(\blx)\}
-\tE[U\{\bl_i(\blx)\}\mid\mf_{i-1}]$$
satisfy $
\sup_i\tE(D_i^U)^2
\leq\sup_i\tE U\{\bl_i(\blx)\}^2
=\sup_i\tE V\{\bl_i(\blx)\}<\infty$.
Thus $\sum_i i^{-2}\tE(D_i^U)^2<\infty$, and the strong law of large
numbers for martingale differences \cite[Theorem~2.18]{martclt} yields
$n^{-1}\sum_{i=1}^nD_i^U\to0$ almost surely. Summing the drift inequality and telescoping now gives
\[
(1-\sqrt{a_{\blx}})\sum_{i=1}^nU\{\bl_{i-1}(\blx)\}
\leq n\sqrt{b_{\blx}}+\sum_{i=1}^nD_i^U
+U\{\bl_0(\blx)\}-U\{\bl_n(\blx)\}.
\]
Since $U\geq0$, it follows that
\begin{equation}\label{eq:pathwise-occupation-moment}
\limsup_{n\to\infty}\mathcal M_{n,\blx}(U)
\leq\frac{\sqrt{b_{\blx}}}{1-\sqrt{a_{\blx}}}<\infty
\qquad\text{a.s.}
\end{equation}
In particular, $\sup_n\mathcal M_{n,\blx}(U)<\infty$ almost surely,
because each of the finitely many initial averages is finite. For each
such sample path,
\[
\sup_n\mathcal M_{n,\blx}\{l:\|l\|>R\}
\leq e^{-sR/2}\sup_n\mathcal M_{n,\blx}(U)\to0.
\]
The state occupation measures are therefore tight on that path.
The fixed feature marginal $\Gamma_\phi$ is tight, and the target and
allocation coordinates range over compact sets. A union bound on the
complements of compact product sets consequently proves tightness of
$\{\mathcal Q_n\}$ on the same path.

We next prepare a common probability-one event on which every
subsequential limit satisfies stationarity. For $f\in C_b(W_\phi)$,
define the bounded continuous function
\[
G_f(l,r,v,a)=p_{\blx}\left[
a f\{l+(1-r)v\}+(1-a)f(l-rv)-f(l)\right].
\]
Here the coordinate $a$ is kept separate from the discontinuous score
rule, so $G_f$ is continuous even where $D(l,r,v)=0$.
Covariate independence and the allocation rule imply
\[
\tE\{f(\bl_i(\blx))\mid\mf_{i-1}\}
=P_{\hat\bth_{i-1},\blx}f(\bl_{i-1}(\blx)).
\]
Consequently,
$D_i(f)=f(\bl_i(\blx))-P_{\hat\bth_{i-1},\blx}f(\bl_{i-1}(\blx))$
is a martingale difference with $|D_i(f)|\leq2\|f\|_\infty$, so the strong law for martingales gives $n^{-1}\sum_{i=1}^nD_i(f)\to0$ almost surely. It then follows that
\begin{equation}\label{eq:stationarity-n}
\mathcal Q_n(G_f)
=\frac{f(\bl_n(\blx))-f(\bl_0(\blx))}n
-\frac1n\sum_{i=1}^nD_i(f)\to0
\qquad\text{a.s.}
\end{equation}
Choose a countable uniformly dense family in $C_0(W_\phi)$ and
intersect the events in \eqref{eq:stationarity-n} for this family with
the pathwise tightness event and the target strong-consistency event
from Proposition~\ref{prop::consistency}. The resulting event has
probability one. On it, \eqref{eq:stationarity-n} holds for every
$f\in C_0(W_\phi)$ by uniform approximation, since
$\|G_f-G_{\tilde f}\|_\infty\leq2p_{\blx}\|f-\tilde f\|_\infty$.

Fix any sample path in this event. By Prokhorov's theorem, every
subsequence of $\{\mathcal Q_n\}$ has a weakly convergent further
subsequence. Let $\mathcal Q$ be any such limit, and let $\mu$ be its
state marginal. All the following limit arguments are on this fixed
path. Strong consistency of the target allocation proportion and Ces\`aro averaging give
\[
\mathcal Q_n(|r-\rho_{\bth_0}(\blx)|)
=\frac1n\sum_{i=1}^n|\rho_{\hat\bth_{i-1}}(\blx)-\rho_{\bth_0}(\blx)|
\to0.
\]
The integrand is nonnegative, bounded and continuous, so
$\mathcal Q(|r-\rho_{\bth_0}(\blx)|)=0$, and hence
$\mathcal Q\{(l,r,v,a):r=\rho_{\bth_0}(\blx)\}=1$.
Because taking a
product with a fixed probability measure is continuous for weak
convergence, the product identity \eqref{eq:product-n} passes to the limit, so
\begin{equation}\label{eq:limit-product}
\mathcal Q_{l,r,v}(dl,dr,dv)
=\mu(dl)\delta_{\rho_{\bth_0}(\blx)}(dr)\Gamma_\phi(dv).
\end{equation}

Every coordinate of the limit is now identified except the allocation
value $a$. We consider the following closed subset of $\mathcal E$:
\[
\mathcal G=
\{D(l,r,v)\geq0,\ a=q\}
\ \cup\ \{D(l,r,v)\leq0,\ a=p\}
\ \cup\ \{D(l,r,v)=0,\ a\in[q,p]\}.
\]
Every $\mathcal Q_n$ is supported on $\mathcal G$, so the limit is
supported there too. Hence $a=g\{D(l,\rho_{\bth_0}(\blx),v)\}$ whenever the score
is nonzero, but its value is left unrestricted within
$[q,p]$ when the score is zero. The zero feature requires a separate derivation. Let
$w_0=\Gamma_\phi(\{0\})$. Since $a_r(l,0)=1/2$, we have
\[
\mathcal Q_n\geq
w_0\mathcal R_n(dl,dr)\delta_0(dv)\delta_{1/2}(da).
\]
Measure domination is preserved under weak convergence, as follows by passing to the limit in the integral inequality for every nonnegative bounded continuous function. By \eqref{eq:limit-product}, under the limiting measure, the probability that the feature coordinate $v$ equals zero is $w_0$, the probability that the original feature distribution assigns to zero. Therefore the restriction of $\mathcal Q$ to $v=0$ is
\begin{equation}\label{eq:zero-feature}
w_0\mu(dl)\delta_{\rho_{\bth_0}(\blx)}(dr)\delta_0(dv)\delta_{1/2}(da).
\end{equation}
This prevents an artificial jump in the allocation probability at a zero feature even if such features have positive probability.

It remains to identify the allocation rule on the score boundary.
We first establish invariance without specifying that rule, thereby
avoiding a circular appeal to the absolute continuity of $\mu$.
By \eqref{eq:stationarity-n} and continuity of $G_f$, every candidate
limit satisfies $\mathcal Q(G_f)=0$ for all $f\in C_0(W_\phi)$.
Disintegrate $\mathcal Q$ with respect to its $(l,v)$-marginal
$\mu\otimes\Gamma_\phi$, and write
$\alpha(l,v)=\tE_{\mathcal Q}[a\mid l,v]$.
Since $(l,v)$ and $a$ take values in standard Borel spaces, $\alpha$ admits a Borel-measurable version, which takes values in $[q,p]$ almost
everywhere. We redefine this version to equal
$1/2$ on the exceptional null set, giving an everywhere well-defined
function. Since $G_f$ is linear in $a$, taking expectations under $\mathcal Q$ conditional on $(l,v)$ and using $\tE_{\mathcal Q}(a\mid l,v)=\alpha(l,v)$, we obtain
\[
0=\mathcal Q(G_f)
=p_{\blx}\int\{K_\alpha f(l)-f(l)\}\,\mu(dl),
\qquad f\in C_0(W_\phi).
\]
The class $C_0(W_\phi)$ determines finite Borel measures on this
finite-dimensional space. Thus these identities imply
\begin{equation}\label{eq:relaxed-invariance}
\mu\{(1-p_{\blx})I+p_{\blx}K_\alpha\}=\mu,
\qquad\text{equivalently }\mu K_\alpha=\mu,
\end{equation}
where $K_\alpha$ is the kernel in Lemma~\ref{l:smoothing} with target $\rho_{\bth_0}(\blx)$. Now Lemma~\ref{l:smoothing} applies to this relaxed invariant measure and gives
$\mu\ll\lambda_{W_\phi}$. This step rules out mass on the
nonzero-feature score boundary, before the original kernel is identified.
Applying \eqref{eq:boundary-product} to this candidate state measure
shows $(\mu\otimes\Gamma_\phi)(\mathcal B_{\rho_{\bth_0}(\blx)})=0$. Off the score boundary,
support on $\mathcal G$ already fixes $a=a_{\rho_{\bth_0}(\blx)}(l,v)$. At $v=0$,
\eqref{eq:zero-feature} fixes $a=1/2$. Therefore
$a=a_{\rho_{\bth_0}(\blx)}(l,v)$ holds $\mathcal Q$-almost everywhere,
and hence $\alpha(l,v)=a_{\rho_{\bth_0}(\blx)}(l,v)$
$(\mu\otimes\Gamma_\phi)$-almost everywhere.
Equation~\eqref{eq:relaxed-invariance} now gives
$\mu P_{\bth_0,\blx}=\mu$. Uniqueness in Proposition~\ref{prop:lk}
implies $\mu=\mu_{\bth_0,\blx}$. Thus the whole limiting measure is
independent of the chosen sample path and subsequence, and equals
\begin{equation}\label{eq:Qstar}
\mathcal Q_*(dl,dr,dv,da)
=\mu_{\bth_0,\blx}(dl)\delta_{\rho_{\bth_0}(\blx)}(dr)\Gamma_\phi(dv)
\delta_{a_{\rho_{\bth_0}(\blx)}(l,v)}(da).
\end{equation}
On every path in the probability-one event above, the sequence is tight
and all its subsequential limits equal $\mathcal Q_*$. It follows that
$\mathcal Q_n\Rightarrow\mathcal Q_*$ in the weak topology almost surely.
Taking state marginals gives \eqref{eq:occupation}. It remains to translate this occupation-measure limit into a
statement about the realized treatment counts $N_{n,1}(\blx)/N_n(\blx)$.

Since $a$ is a bounded continuous coordinate, \eqref{eq:augmented} and \eqref{eq:Qstar} give
\begin{equation}\label{eq:averageprob}
\frac1n\sum_{i=1}^n \bar\omega_{\hat\bth_{i-1},\blx}(\bl_{i-1}(\blx))
=\mathcal Q_n(a)\to\mathcal Q_*(a)=\nu_{\bth_0}(\blx)
\qquad\text{a.s.}
\end{equation}
Define the bounded martingale difference $
\xi_{i,\blx}=\ind_{\{\bx_i=\blx\}}T_i-p_{\blx}\bar\omega_{\hat\bth_{i-1},\blx}(\bl_{i-1}(\blx))$.
Its conditional mean is zero by the independence of covariates
and the definition of $\bar\omega$. Since $|\xi_{i,\blx}|\leq1$, the strong law for martingales gives $n^{-1}\sum_{i=1}^n\xi_{i,\blx}\to0$ almost surely.
Combining this with \eqref{eq:averageprob}, we obtain
\[
\frac{N_{n,1}(\blx)}n
=\frac1n\sum_{i=1}^n\xi_{i,\blx}
+\frac{p_{\blx}}{n}\sum_{i=1}^n \bar\omega_{\hat\bth_{i-1},\blx}(\bl_{i-1}(\blx))
\to p_{\blx}\nu_{\bth_0}(\blx)\qquad\text{a.s.}
\]
Finally, $N_n(\blx)/n\to p_{\blx}>0$ a.s., so dividing the two limits yields $N_{n,1}(\blx)/N_n(\blx)
\to \nu_{\bth_0}(\blx)$ a.s.
\end{proof}

\subsection{Auxiliary lemmas}
\begin{lemma}\label{l:reference}
There exist $\eta>0$ and a bounded, compactly supported probability
density $h$ on $W_\phi$ such that
\begin{equation}\label{eq:lower}
\widetilde P_{\bth_0,\blx}^{n_c}(l,B)\geq\eta\int\ind_B(l+v)h(v)\,\lambda_{W_\phi}(dv),
\qquad l\in W_\phi.
\end{equation}
The density $h$ has mean zero and positive definite covariance on $W_\phi$.
\end{lemma}

\begin{proof}
Let $\phi(\bz_1),\ldots,\phi(\bz_{n_c})$ be independent with common law
$\Gamma_\phi$. Their sum $\sum_{j=1}^{n_c}\phi(\bz_j)$ has law
$\Gamma_\phi^{*n_c}$.
First restrict the $n_c$-step transition to the two disjoint assignment
paths consisting entirely of treatment assignments or entirely of
control assignments. Conditional on any feature sequence, the probability
of each path is a product of $n_c$ factors, each at least $q$.
The final displacements along the two paths are respectively
$(1-\rho_{\bth_0}(\blx))\sum_{j=1}^{n_c}\phi(\bz_j)$ and $-\rho_{\bth_0}(\blx)\sum_{j=1}^{n_c}\phi(\bz_j)$. Consequently,
\begin{equation}\label{eq:paths}
\widetilde P_{\bth_0,\blx}^{n_c}(l,B)\geq q^{n_c}\left[
P\{l+(1-\rho_{\bth_0}(\blx))\sum_{j=1}^{n_c}\phi(\bz_j)\in B\}
+P\{l-\rho_{\bth_0}(\blx)\sum_{j=1}^{n_c}\phi(\bz_j)\in B\}\right].
\end{equation}
Since $f_c$ in \eqref{eq:spreadout} is integrable, for some finite $M$, the set $A=\{v\in W_\phi:\|v\|\leq M,\ 0<f_c(v)\leq M\}$
has probability $w=\int_A f_c(v)\,\lambda_{W_\phi}(dv)>0$. Define
$f_A(v)=w^{-1}f_c(v)\ind_A(v)$ and let $V_A$ have this density.
Then $f_A$ is bounded and supported in a bounded set. Let $J$ be a Bernoulli variable with $P(J=1)=\rho_{\bth_0}(\blx)$ and independent of $V_A$. Let $U=(J-\rho_{\bth_0}(\blx))V_A$. Then its density is
\begin{equation}\label{eq:h}
h(v)=\rho_{\bth_0}(\blx)(1-\rho_{\bth_0}(\blx))^{-\dim W_\phi}f_A\{v/(1-\rho_{\bth_0}(\blx))\}
+(1-\rho_{\bth_0}(\blx))\rho_{\bth_0}(\blx)^{-\dim W_\phi}f_A(-v/\rho_{\bth_0}(\blx)).
\end{equation}
$U$ is bounded and compactly supported, and
\begin{equation}\label{eq:cov}
\tE U=0,\qquad
\Sigma:=\tE UU^\T=\rho_{\bth_0}(\blx)(1-\rho_{\bth_0}(\blx))\tE V_AV_A^\T.
\end{equation}
For every nonzero $u\in W_\phi$, the hyperplane $\{v:u^\T v=0\}$ has
$\lambda_{W_\phi}$-measure zero. Since $V_A$ has a probability density,
$\tE(u^\T V_A)^2>0$, and hence $\Sigma$ is positive definite.

Applying \eqref{eq:spreadout} to \eqref{eq:paths} and restricting the density component to $A$ gives
\begin{align*}
\widetilde P_{\bth_0,\blx}^{n_c}(l,B)&\geq q^{n_c}c_f w\bigl[P\{l+(1-\rho_{\bth_0}(\blx))V_A\in B\}
                    +P\{l-\rho_{\bth_0}(\blx)V_A\in B\}\bigr]\\
&\geq q^{n_c}c_f w\bigl[\rho_{\bth_0}(\blx)P\{l+(1-\rho_{\bth_0}(\blx))V_A\in B\}
              +(1-\rho_{\bth_0}(\blx))P\{l-\rho_{\bth_0}(\blx)V_A\in B\}\bigr].
\end{align*}
Then with $\eta=q^{n_c}c_{f} w\in(0,1)$
and density \eqref{eq:h}, \eqref{eq:lower} is proved.
\end{proof}

\begin{lemma}\label{l:convolution}
Let $h$ be the density in Lemma~\ref{l:reference}, and let $h^{*m}$
denote its $m$-fold convolution. For each $D<\infty$, there exist
$m_D\geq2$ and $c_D>0$ such that
\begin{equation}\label{eq:convolution}
\inf_{\|v\|\leq D}h^{*m}(v)\geq c_Dm^{-\dim W_\phi/2},
\qquad m\geq m_D.
\end{equation}
\end{lemma}
\begin{proof}
Let
$\chi(t)=\int e^{it^\T v}h(v)\,dv$. Boundedness and integrability of $h$
imply $h\in L^2$, so Plancherel's theorem gives
$\int|\chi(t)|^2dt<\infty$. Also, $\chi(t)\to0$ as $\|t\|\to\infty$
by the Riemann--Lebesgue lemma. For $t\ne0$, if $|\chi(t)|=1$, it will force $e^{it^\T U}$ to be constant almost surely, placing
$U$ on a countable union of parallel hyperplanes, contrary to its density.
Consequently, for every $\delta>0, \kappa_\delta:=\sup_{\|t\|\geq\delta}|\chi(t)|<1.$
The mean and covariance in \eqref{eq:cov} yield
\[
\chi(t)=1-\tfrac12t^\T\Sigma t+o(\|t\|^2),\qquad t\to0.
\]
Since $\Sigma$ is positive definite, for some $c>0$ and sufficiently
small $\delta>0$, we have $|\chi(t)|\leq e^{-c\|t\|^2}$ when
$\|t\|\leq\delta$. For fixed $t$,
$\chi(t/\sqrt m)^m\to e^{-t^\T\Sigma t/2}$.
On $\|t\|\leq\delta\sqrt m$, dominated convergence applies with
the bound $e^{-c\|t\|^2}+e^{-t^\T\Sigma t/2}$. On the complement,
$$
\int_{\|t\|>\delta\sqrt m}|\chi(t/\sqrt m)|^m\,dt
=m^{\dim W_\phi/2}\int_{\|u\|>\delta}|\chi(u)|^m\,du
\leq m^{\dim W_\phi/2}\kappa_\delta^{m-2}\int|\chi(u)|^2du
\to0.
$$
The Gaussian integral over that complement tends to zero too. Thus
\begin{equation}\label{eq:fourier-L1}
\int\left|\chi(t/\sqrt m)^m-e^{-t^\T\Sigma t/2}\right|dt
\to0.
\end{equation}
For $m\geq2$, $\chi^m$ is integrable, so Fourier inversion supplies
continuous densities and \eqref{eq:fourier-L1} implies
\begin{equation*}
\sup_{y\in W_\phi}\left|m^{\dim W_\phi/2}h^{*m}(\sqrt m\,y)
-\varphi_\Sigma(y)\right|\to0,
\end{equation*}
where $\varphi_\Sigma$ is the centered Gaussian density with covariance
$\Sigma$. For $\|v\|\leq D$, $v/\sqrt m\to0$ uniformly, and
$\varphi_\Sigma(0)>0$. Taking $c_D=\varphi_\Sigma(0)/4$ and increasing $m_D$ proves
\eqref{eq:convolution}. The local central limit estimate has thus been verified for the bounded reference density.
\end{proof}

\begin{lemma}\label{l:smoothing}
Fix $r\in[\varepsilon,1-\varepsilon]$, and let
$\alpha:W_\phi\times W_\phi\to[q,p]$ be a Borel function. Define
$$K_\alpha(\bl,B)=\int\bigl[\alpha(\bl,v)\ind_B\{\bl+(1-r)v\}
+\{1-\alpha(\bl,v)\}\ind_B(\bl-rv)\bigr]\,\Gamma_\phi(dv).$$
Under Assumption~\ref{assum::conv}, every invariant probability of
$K_\alpha$ is absolutely continuous with respect to $\lambda_{W_\phi}$.
The same is true for $(1-p_{\blx})I+p_{\blx}K_\alpha$.
\end{lemma}

\begin{proof}
For the fixed $r$, apply the construction of Lemma~\ref{l:reference} with $\rho_{\bth_0}(\blx)$ replaced by $r$. Since $q\leq\alpha(l,v)\leq p=1-q$, the construction applies unchanged to $K_\alpha$. And the Lebesgue-decomposition argument of Proposition~\ref{prop:lk}'s proof applies directly. Finally, invariance for $(1-p_{\blx})I+p_{\blx}K_\alpha$ is equivalent
to invariance for $K_\alpha$, since $p_{\blx}>0$.
\end{proof}

\section{Proofs of the central limit theorems}
\subsection{Proof of Proposition~\ref{prop::clt}}
\begin{proof}
The proof proceeds in four stages. We first construct a common
integrable envelope for the influence contributions; this supplies both
the square integrability needed for the martingale-difference property
and the Lindeberg condition with only second moments. We then verify the
martingale-difference property and compute the conditional covariance
$B_i$. Combined with the predictable-covariance limit in
Assumption~\ref{assum::influence-covariance} and the Lindeberg bound,
the martingale CLT gives the limit of $n^{-1/2}\sum_i\bpsi_i$. Assumption~\ref{assum::martingale-rep} then transfers this to the
parameter CLT. The delta method, via Assumption~\ref{assum::rho-smooth},
finally gives the target limit.
Define $J_i=\sum_{\blx\in\mx}\ind_{\{\bx_i=\blx\}}
\sum_{t=0}^1\|\bpsi_t(W_i(t),\blx)\|^2$. Then $\|\bpsi_i\|^2\leq J_i$.
Write $\pi_{i,t}=P(T_i=t\mid\mf_{i-1},\bx_i,\bz_i)$.
Outside the finite initialization, $\pi_{i,t}\geq q>0$. Conditional
independence in Assumption~\ref{assum::ind} therefore gives
\begin{equation*}
q\,\tE[\ind_{\{\bx_i=\blx\}}\|\bpsi_t(W_i(t),\blx)\|^2]
\leq\tE[\ind_{\{\bx_i=\blx\}}\pi_{i,t}
\|\bpsi_t(W_i(t),\blx)\|^2]=\tE[\ind_{\{\bx_i=\blx,T_i=t\}}
\|\bpsi_t(W_i,\blx)\|^2]<\infty.
\end{equation*}
Thus $\tE J_1<\infty$. The $J_i$ are identically distributed and
independent of $\mf_{i-1}$. Moreover, $\bpsi_i$ is a martingale difference, as proved in Proposition~\ref{prop::consistency}.

Let $B_i=\tE(\bpsi_i\bpsi_i^\T\mid\mf_{i-1})$.
The preceding envelope implies $\|B_i\|\leq\tE J_1$ almost surely,
where the matrix norm is the operator norm. Moreover,
\begin{equation}\label{eq:influence-bracket-exact}
B_i=\sum_{\blx\in\mx}p_{\blx}\int_{\mz}\Big[
\omega_{\hat\bth_{i-1}}\{\bl_{i-1}(\blx),\blx,z\}\Xi_1(\blx,z) +\{1-\omega_{\hat\bth_{i-1}}\{\bl_{i-1}(\blx),\blx,z\}\}
\Xi_0(\blx,z)\Big]P_Z(dz).
\end{equation}
This follows by conditioning on the current covariates and
treatment, using randomization independence and independence of the
potential data from the history. The cross-products between the two
treatment branches vanish because $T_i(1-T_i)=0$.

By Assumption~\ref{assum::influence-covariance},
$n^{-1}\sum_{i=1}^nB_i\to\Sigma_{\bth_0}$ in probability.
For any $\epsilon>0$, the expectation of the predictable Lindeberg sum
is bounded by
\[
\tE\left[\frac1n\sum_{i=1}^n
\tE\{\|\bpsi_i\|^2\ind_{\{\|\bpsi_i\|>\epsilon\sqrt n\}}
\mid\mf_{i-1}\}\right]
\leq\tE[J_1\ind_{\{J_1>\epsilon^2n\}}]\to0.
\]
The last convergence uses integrability, and Markov's inequality gives the Lindeberg condition in
probability. The vector martingale CLT \cite{martclt} yields
$n^{-1/2}\sum_{i=1}^n\bpsi_i \id \mathcal{N}(0,\Sigma_{\bth_0})$.
The multiplicative $o(1)$ in Assumption~\ref{assum::martingale-rep}
multiplies a tight normalized martingale sum, and its additive
remainder is $o_p(n^{-1/2})$. Slutsky's theorem therefore proves the
parameter CLT and $\hat\bth_n-\bth_0=O_p(n^{-1/2})$.
For each $\blx$, Assumption~\ref{assum::rho-smooth} and Taylor's theorem give
\begin{align*}
\sqrt n\{\rho_{\hat\bth_n}(\blx)-\rho_{\bth_0}(\blx)\}
&=\dot\rho_{\bth_0}(\blx)^\T\sqrt n(\hat\bth_n-\bth_0)
+O_p\{\sqrt n\|\hat\bth_n-\bth_0\|^2\}\\
&=\dot\rho_{\bth_0}(\blx)^\T\sqrt n(\hat\bth_n-\bth_0)+o_p(1).
\end{align*}
The limiting variance is therefore
$\dot\rho_{\bth_0}(\blx)^\T\Sigma_{\bth_0}
\dot\rho_{\bth_0}(\blx)=\sigma_\rho^2(\blx)$.
\end{proof}

\subsection{Proof of Theorem~\ref{thm::cb-clt}}
\begin{proof}
For $\blx\in\mx$, we use the constant feature direction to express the
count fluctuation in terms of accumulated target-estimation errors,
and then apply the weighted influence CLT of
Lemma~\ref{lem:sequential-influence}. Choose $\mathbf a$ with $\mathbf a^\T\phi(z)=1$ almost surely.
The definition of the imbalance vector gives
\begin{equation*}
N_{n,1}(\blx)-\rho_{\bth_0}(\blx)N_n(\blx)
=\mathbf a^\T\bl_n(\blx)
+\sum_{i=1}^n\ind_{\{\bx_i=\blx\}}
\{\rho_{\hat\bth_{i-1}}(\blx)-\rho_{\bth_0}(\blx)\}.
\end{equation*}
Theorem~\ref{prop::bp} implies
$\mathbf a^\T\bl_n(\blx)/\sqrt n=o_p(1)$.
Strong consistency and Assumption~\ref{assum::rho-smooth} imply that,
for all sufficiently large $i$ on a probability-one event,
\[
\left|\rho_{\hat\bth_{i-1}}(\blx)-\rho_{\bth_0}(\blx)
-\dot\rho_{\bth_0}(\blx)^\T(\hat\bth_{i-1}-\bth_0)\right|
\leq C_{\blx}\|\hat\bth_{i-1}-\bth_0\|^2.
\]
Equation~\eqref{eq:quadratic-parameter-remainder} controls the sum of
these remainders after division by $\sqrt n$; the finite initial
segment also vanishes. Consequently,
\begin{align*}
\frac{N_{n,1}(\blx)-\rho_{\bth_0}(\blx)N_n(\blx)}{\sqrt n}
&=\dot\rho_{\bth_0}(\blx)^\T\frac1{\sqrt n}
\sum_{i=2}^n\ind_{\{\bx_i=\blx\}}(\hat\bth_{i-1}-\bth_0)+o_p(1)\\
&=p_{\blx}\dot\rho_{\bth_0}(\blx)^\T\frac1{\sqrt n}
\sum_{i=2}^n(\hat\bth_{i-1}-\bth_0)+o_p(1)\\
&=p_{\blx}\dot\rho_{\bth_0}(\blx)^\T\frac1{\sqrt n}
\sum_{j=1}^{n-1}w_{n,j}\bpsi_j+o_p(1).
\end{align*}
The second equality uses \eqref{eq:profile-remainder-general}, and the
third uses \eqref{eq:harmonic}, including its control of the
multiplicative remainder in the parameter representation.

Assumption~\ref{assum::influence-covariance} gives the unweighted
predictable covariance limit, and summation by parts in
Lemma~\ref{lem:sequential-influence} transfers it to
\[
\frac1n\sum_{j=1}^{n-1}w_{n,j}^2
\tE(\bpsi_j\bpsi_j^\T\mid\mf_{j-1})
\ip 2\Sigma_{\bth_0}.
\]
Lemma~\ref{lem:sequential-influence} also verifies the weighted Lindeberg condition using only the
finite second moments of the influence functions. Thus the
normalized count numerator converges to a centered normal distribution
with variance
$2p_{\blx}^2\dot\rho_{\bth_0}(\blx)^\T
\Sigma_{\bth_0}\dot\rho_{\bth_0}(\blx)$.
Finally,
\[
\sqrt n\left\{\frac{N_{n,1}(\blx)}{N_n(\blx)}-\rho_{\bth_0}(\blx)\right\}
=\frac n{N_n(\blx)}
\frac{N_{n,1}(\blx)-\rho_{\bth_0}(\blx)N_n(\blx)}{\sqrt n}.
\]
Since $N_n(\blx)/n\to p_{\blx}>0$ almost surely, Slutsky's theorem
proves the stated limit with variance
$2\dot\rho_{\bth_0}(\blx)^\T\Sigma_{\bth_0}
\dot\rho_{\bth_0}(\blx)=2\sigma_\rho^2(\blx)$.
\end{proof}

\subsection{Proof of Theorem~\ref{thm:estimated-clt}}
\begin{proof}
The parameter and target CLTs have already been established in
Proposition~\ref{prop::clt}. We now combine the approximation of the
imbalance occupation term with the accumulated parameter influence
sum, using Lemma~\ref{lem:sequential-influence}.

First, we verify the martingale-difference property of \eqref{eq:eta}. $\tE\{T_i-\pi_i\mid\mf_{i-1},\bx_i,\bz_i\}=0$ by the definition of $\pi_i$.
Since the incoming prognostic feature is independent of the history and of
$\bx_i$, integration over that feature on $\{\bx_i=\blx\}$ gives $
\tE\{\pi_i\mid\mf_{i-1},\bx_i=\blx\}
=\bar\omega_{\hat\bth_{i-1},\blx}(\bl_{i-1}(\blx))$. Finally, $
\tE\{\bm1_{\{\bx_i=\blx\}}-p_{\blx}\mid\mf_{i-1}\}=0$,
and the other factor in the third component of \eqref{eq:eta} is
$\mf_{i-1}$-measurable. Iterated conditioning therefore shows that each
of its three components, and hence $\eta_{i,\blx}$, has conditional mean
zero given $\mf_{i-1}$.
Adding the three components and using the definition of $h_{\bth,\blx}$ yields
\begin{align*}
\eta_{i,\blx}
={}&\bm1_{\{\bx_i=\blx\}}
\{T_i-\bar\omega_{\hat\bth_{i-1},\blx}(\bl_{i-1}(\blx))\}+\{\bm1_{\{\bx_i=\blx\}}-p_{\blx}\}
\{\bar\omega_{\hat\bth_{i-1},\blx}(\bl_{i-1}(\blx))
-\nu_{\hat\bth_{i-1}}(\blx)\}\\
={}&\bm1_{\{\bx_i=\blx\}}\{T_i-\nu_{\hat\bth_{i-1}}(\blx)\}
-h_{\hat\bth_{i-1},\blx}\{\bl_{i-1}(\blx)\}.
\end{align*}
Rearranging this equation, summing over subjects, and applying
\eqref{eq:ma} give
\begin{equation}
\frac{N_{n,1}(\blx)-\nu_{\bth_0}(\blx)N_n(\blx)}{\sqrt n}
=\frac1{\sqrt n}\sum_{i=1}^n q_{i,\blx}+\frac1{\sqrt n}\sum_{i=1}^n\ind_{\{\bx_i=\blx\}}
\{\nu_{\hat\bth_{i-1}}(\blx)-\nu_{\bth_0}(\blx)\}+o_p(1).
\label{eq:count-decomp}
\end{equation}
By strong consistency and Assumption~\ref{assum::nu-smooth}, a Taylor
expansion of $\nu_{\bth}(\blx)$ has a uniformly bounded quadratic
remainder in a neighborhood eventually containing the estimates.
Equation~\eqref{eq:quadratic-parameter-remainder} makes the sum of these
remainders $o_p(\sqrt n)$. To replace the subgroup indicators in the
linear term by $p_{\blx}$, apply
\eqref{eq:profile-remainder-general} with $d=\dot\nu_{\bth_0}(\blx)$:
\begin{equation}\label{eq:profile-remainder}
\frac1{\sqrt n}\sum_{i=2}^n
\{\ind_{\{\bx_i=\blx\}}-p_{\blx}\}
\dot\nu_{\bth_0}(\blx)^\T(\hat\bth_{i-1}-\bth_0)=o_p(1).
\end{equation}
Together with \eqref{eq:harmonic}, these results give
\begin{equation}\label{eq:sequential}
\frac1{\sqrt n}\sum_{i=1}^n\ind_{\{\bx_i=\blx\}}
\{\nu_{\hat\bth_{i-1}}(\blx)-\nu_{\bth_0}(\blx)\}
=p_{\blx}\dot\nu_{\bth_0}(\blx)^\T
\frac1{\sqrt n}\sum_{j=1}^{n-1}w_{n,j}\bpsi_j+o_p(1).
\end{equation}

Next, we verify the joint Lindeberg condition. The parameter block is handled by \eqref{eq:weighted-influence-lindeberg}. For its scalar assignment block, for $\epsilon>0$,
\[
\frac1n\sum_{i=1}^n\tE[
q_{i,\blx}^2\ind_{\{|q_{i,\blx}|>\epsilon\sqrt n\}}
\mid\mf_{i-1}]
\leq\epsilon^{-\delta}n^{-\delta/2}
\frac1n\sum_{i=1}^n\tE(|q_{i,\blx}|^{2+\delta}\mid\mf_{i-1})
=o_p(1)
\]
by Assumption~\ref{assum::bracket}. To combine the two blocks, for
$u,v\geq0$ and $c>0$, use
\[
(u^2+v^2)\ind_{\{u^2+v^2>c^2\}}
\leq2u^2\ind_{\{u>c/\sqrt2\}}
+2v^2\ind_{\{v>c/\sqrt2\}}.
\]
With $u=|q_{i,\blx}|$ and $v=w_{n,i}\|\bpsi_i\|$, this proves
the Lindeberg condition for the whole vector $\boldsymbol U_{n,i,\blx}$.
Together with \eqref{eq:bracket}, the triangular-array martingale CLT
gives
\begin{equation}\label{eq:joint}
\frac1{\sqrt n}\sum_{i=1}^n
\begin{pmatrix}q_{i,\blx}\\w_{n,i}\bpsi_i\end{pmatrix}
\id \mathcal{N} \left(0,
\begin{pmatrix}\Sigma_A(\blx)&C_A(\blx)^\T\\C_A(\blx)&2\Sigma_{\bth_0}\end{pmatrix}
\right).
\end{equation}
The lower-right covariance block is also verified directly by
Lemma~\ref{lem:sequential-influence}; the remaining variance and
cross-covariance limits are supplied by Assumption~\ref{assum::bracket}.

Combining \eqref{eq:count-decomp}, \eqref{eq:sequential} and
\eqref{eq:joint}, the numerator
divided by $\sqrt n$ converges to $Z_A+p_{\blx}\dot\nu_{\bth_0}(\blx)^{\T}Z_W$, with variance
$\Sigma_A(\blx)+2p_{\blx}\dot\nu_{\bth_0}(\blx)^{\T}C_A(\blx)+2p_{\blx}^2\dot\nu_{\bth_0}(\blx)^\T\Sigma_{\bth_0}\dot\nu_{\bth_0}(\blx)$.
Finally,
\[
\sqrt n\left\{\frac{N_{n,1}(\blx)}{N_n(\blx)}-\nu_{\bth_0}(\blx)\right\}
=\frac{n}{N_n(\blx)}
\frac{N_{n,1}(\blx)-\nu_{\bth_0}(\blx)N_n(\blx)}{\sqrt n},
\]
and $N_n(\blx)/n\to p_{\blx}>0$ almost surely. Slutsky's theorem proves
\eqref{eq:variance}.
\end{proof}

\subsection{Auxiliary lemma}
\begin{lemma}\label{lem:sequential-influence}
Under the conditions of Proposition~\ref{prop::clt},
\begin{equation}\label{eq:harmonic}
\frac1{\sqrt n}\sum_{m=1}^{n-1}(\hat\bth_m-\bth_0)
=\frac1{\sqrt n}\sum_{j=1}^{n-1}w_{n,j}\bpsi_j+o_p(1),
\end{equation}
and the martingale sum on the right converges in distribution to
$\mathcal{N}(0,2\Sigma_{\bth_0})$. Also,
\begin{equation}\label{eq:quadratic-parameter-remainder}
\frac1{\sqrt n}\sum_{m=1}^{n-1}\|\hat\bth_m-\bth_0\|^2=o_p(1).
\end{equation}
For every fixed vector $d$ and subgroup $\blx$,
\begin{equation}\label{eq:profile-remainder-general}
\frac1{\sqrt n}\sum_{i=2}^n
\{\ind_{\{\bx_i=\blx\}}-p_{\blx}\}
d^\T(\hat\bth_{i-1}-\bth_0)=o_p(1).
\end{equation}
\end{lemma}
\begin{proof}
Let $S_m=\sum_{j=1}^m\bpsi_j$. The proof of
Proposition~\ref{prop::clt} gives $\tE\|S_m\|^2\leq Cm$.
Write the representation as
\[
\hat\bth_m-\bth_0=S_m/m+e_mS_m/m+r_m,
\qquad e_m\to0,\quad\sqrt m\,\|r_m\|\to0\quad\text{a.s.}
\]
The same estimates apply if the multiplicative remainder is a matrix
with norm tending to zero. Since
\[
\tE\left[\frac1{\sqrt n}\sum_{m=1}^{n-1}\frac{\|S_m\|}{m}\right]
\leq\frac{\sqrt C}{\sqrt n}\sum_{m=1}^{n-1}m^{-1/2}\leq2\sqrt C,
\]
the expression in brackets is tight. Given $\epsilon>0$, choose $M$ such that $P(\sup_{m\geq M}|e_m|>\epsilon)\leq\epsilon$. The finite initial sum divided by
$\sqrt n$ vanishes almost surely, and the remaining sum with $e_m$
is bounded by $\epsilon$ times this tight quantity. Letting
$\epsilon\downarrow0$ proves its negligibility in probability.
Similarly, $n^{-1/2}\sum_{m<n}\|r_m\|\to0$ almost surely by
$\sum_{m<n}m^{-1/2}\leq2\sqrt n$ and a finite-initial-segment argument.
Interchanging the two finite sums in $\sum_{m<n}S_m/m$ proves
\eqref{eq:harmonic}.

For the quadratic remainder, localize to an event of arbitrarily high
probability on which $|e_m|\leq1$ and $\|r_m\|\leq m^{-1/2}$ for
all $m\geq M$. On this event the tail of the sum in
\eqref{eq:quadratic-parameter-remainder} is at most
\[
\frac8{\sqrt n}\sum_{m=M}^{n-1}\frac{\|S_m\|^2}{m^2}
+\frac2{\sqrt n}\sum_{m=M}^{n-1}\frac1m.
\]
Its stochastic term has expectation $O(\log n/\sqrt n)$, and the
deterministic term has the same vanishing bound. The finite initial
segment vanishes almost surely, which proves
\eqref{eq:quadratic-parameter-remainder}.

To prove \eqref{eq:profile-remainder-general}, recall from
Proposition~\ref{prop::consistency} that $\hat\bth_m\to\bth_0$
almost surely. For fixed $\epsilon>0$ and $M$, replace
$\hat\bth_{i-1}-\bth_0$ in the sum for $i>M$ by its product with
$\ind_{\{\|\hat\bth_{i-1}-\bth_0\|\leq\epsilon\}}$.
This multiplier is predictable. Independence of $\bx_i$ from
$\mf_{i-1}$ makes the resulting summands martingale differences,
whose normalized sum has second moment at most
$p_{\blx}(1-p_{\blx})\|d\|^2\epsilon^2$.
For large $M$ the replacement changes no tail term with arbitrarily
high probability. The finite initial sum vanishes after division by
$\sqrt n$; Chebyshev's inequality and then $\epsilon\downarrow0$
give \eqref{eq:profile-remainder-general}.

It remains to prove the weighted martingale CLT. The weights obey
\[
\max_j w_{n,j}=H_{n-1}=O(\log n),\qquad
\sum_{j=1}^{n-1}w_{n,j}=n-1,\qquad
\sum_{j=1}^{n-1}w_{n,j}^2=2(n-1)-H_{n-1}.
\]
Let $A_k=\sum_{j=1}^k(B_j-\Sigma_{\bth_0})$.
In both design classes, $A_k/k\to0$ in probability, and the uniform
bound on $B_j$ implies $\tE\|A_k\|=o(k)$.
Since $w_{n,j}^2$ decreases in $j$ and $w_{n,n}=0$, summation by parts gives
\begin{equation}\label{eq:to}
\tE\left\|\frac1n\sum_{j=1}^{n-1}w_{n,j}^2(B_j-\Sigma_{\bth_0})\right\|
\leq\frac1n\sum_{j=1}^{n-1}
(w_{n,j}^2-w_{n,j+1}^2)\tE\|A_j\|\to0.
\end{equation}
Indeed, split the sum at a fixed $j_0$. The finitely many terms with
$j<j_0$ contribute $O(\log^2n/n)$, since $w_{n,j}^2\leq H_{n-1}^2=O(\log^2n)$
and $\tE\|A_j\|$ is bounded for each fixed $j$. For $j\geq j_0$, choose
$j_0$ large enough that $\tE\|A_j\|\leq\epsilon j$; using the identity
$\sum_jj(w_{n,j}^2-w_{n,j+1}^2)=\sum_jw_{n,j}^2$, this tail contributes
at most $\epsilon n^{-1}\sum_jw_{n,j}^2\to2\epsilon$. Letting $\epsilon\downarrow0$
completes the derivation of \eqref{eq:to}.
Hence the weighted predictable covariance converges to $2\Sigma_{\bth_0}$.
For any $\epsilon>0$, its Lindeberg sum has expectation bounded by
\begin{equation}\label{eq:weighted-influence-lindeberg}
\frac1n\sum_{j=1}^{n-1}w_{n,j}^2
\tE\left[J_1\ind_{\{J_1>\epsilon^2n/H_{n-1}^2\}}\right]
\to0,
\end{equation}
since $n/H_{n-1}^2\to\infty$ and $\tE J_1<\infty$.
Thus Lindeberg holds in probability, and the vector martingale CLT
proves the asserted weighted limit.
\end{proof}

\section{Proofs of the asymptotic inference results}
\subsection{Proof of Proposition~\ref{p:exact}}
\begin{proof}
Since $N_{n,1}(\blx)=N_n(\blx)\hat\pi_n(\blx)$ and $N_{n,0}(\blx)=N_n(\blx)(1-\hat\pi_n(\blx))$,
\begin{eqnarray*}
& &\hat\tau_{\rm dim}(\blx)-\tau(\blx)\\
&=&\frac1{N_n(\blx)\hat\pi_n(\blx)}\sum_i \ind_{\{\bx_i=\blx\}}T_i
  (\mu_1(\blx)+\beta_{\blx}^{\T}\phi(\bz_i)+\varepsilon_{1,i}(\blx))\\
& &\quad-\frac1{N_n(\blx)(1-\hat\pi_n(\blx))}\sum_i \ind_{\{\bx_i=\blx\}}(1-T_i)
  (\mu_0(\blx)+\beta_{\blx}^{\T}\phi(\bz_i)+\varepsilon_{0,i}(\blx))
  -(\mu_1(\blx)-\mu_0(\blx))\\
&=&\frac{\sum_i \ind_{\{\bx_i=\blx\}}T_i\varepsilon_{1,i}(\blx)}{N_n(\blx)\hat\pi_n(\blx)}
 -\frac{\sum_i \ind_{\{\bx_i=\blx\}}(1-T_i)\varepsilon_{0,i}(\blx)}{N_n(\blx)(1-\hat\pi_n(\blx))}+\frac{\beta_{\blx}^{\T}}{N_n(\blx)}\sum_i \ind_{\{\bx_i=\blx\}}
 \left\{\frac{T_i}{\hat\pi_n(\blx)}-\frac{1-T_i}{1-\hat\pi_n(\blx)}\right\}\phi(\bz_i)\\
&=&\frac{\sum_i \ind_{\{\bx_i=\blx\}}T_i\varepsilon_{1,i}(\blx)}{N_n(\blx)\hat\pi_n(\blx)}
 -\frac{\sum_i \ind_{\{\bx_i=\blx\}}(1-T_i)\varepsilon_{0,i}(\blx)}{N_n(\blx)(1-\hat\pi_n(\blx))}
 +\frac{\beta_{\blx}^{\T}\sum_i \ind_{\{\bx_i=\blx\}}(T_i-\hat\pi_n(\blx))\phi(\bz_i)}
 {N_n(\blx)\hat\pi_n(\blx)(1-\hat\pi_n(\blx))}.
\end{eqnarray*}
Multiplying by $\sqrt{N_n(\blx)}$ gives \eqref{eq:exactgeneral}.
\end{proof}

\subsection{Proof of Theorem~\ref{t:dim-cb}}
\begin{proof}
For $\blx\in\mx$, Assumption~\ref{assum::ind} and the strong law give
$N_n(\blx)/n\to p_{\blx}>0$ almost surely. Theorem~\ref{thm::cb}
and parameter consistency imply
$\hat\pi_n(\blx)\to\rho_{\bth_0}(\blx)$ and
$\rho_{\hat\bth_n}(\blx)\to\rho_{\bth_0}(\blx)$ almost surely.
The finitely many initialization observations contribute $o_p(1)$ at
the $n^{-1/2}$ scale and do not affect the arguments below.
We first show that the feature term in Proposition~\ref{p:exact}
is negligible, then establish the residual martingale CLT and consistency
of the variance estimator.

Let $m_\phi=\tE\phi(\bz)$, and choose $\mathbf{a}$ such that
$\mathbf{a}^{\T}\phi(\bz)=1$ almost surely. Adding and subtracting the historical targets and then centering the
features yields
\begin{eqnarray}\label{eq:uncenteredexact}
\nonumber & &  \sum_i\ind_{\{\bx_i=\blx\}}(T_i-\hat\pi_n(\blx))\phi(\bz_i) \\
\nonumber &=& \bl_n(\blx)
+\sum_i\ind_{\{\bx_i=\blx\}}
 \{\rho_{\hat\bth_{i-1}}(\blx)-\rho_{\bth_0}(\blx)\}
 \{\phi(\bz_i)-m_\phi\}\\
& &+\{\rho_{\bth_0}(\blx)-\hat\pi_n(\blx)\}
 \sum_i\ind_{\{\bx_i=\blx\}}\{\phi(\bz_i)-m_\phi\} +m_\phi\left\{\sum_i\ind_{\{\bx_i=\blx\}}
 \rho_{\hat\bth_{i-1}}(\blx)-N_{n,1}(\blx)\right\}.
\end{eqnarray}
The first and last terms together equal
$(I-m_\phi \mathbf{a}^{\T})\bl_n(\blx)=O_p(1)$ by Theorem~\ref{prop::bp}.
The second term is a sum of martingale differences, since the new centered feature is independent of the history and predictive covariate.
Orthogonality gives
\begin{eqnarray*}
& &\tE\left\|\frac1{\sqrt n}\sum_i\ind_{\{\bx_i=\blx\}}
 \{\rho_{\hat\bth_{i-1}}(\blx)-\rho_{\bth_0}(\blx)\}
 \{\phi(\bz_i)-m_\phi\}\right\|^2\\
&=&\frac{p_{\blx}\tE\|\phi(\bz)-m_\phi\|^2}{n}
 \sum_i\tE\{\rho_{\hat\bth_{i-1}}(\blx)-\rho_{\bth_0}(\blx)\}^2
 \to0.
\end{eqnarray*}
Here bounded target probabilities and target consistency imply convergence
of the expectations to zero. The third
term is $o_p(\sqrt n)$, because its coefficient tends to zero and the
centered feature sum is $O_p(\sqrt n)$. Consequently,
\begin{equation}\label{eq:cb-inference-feature}
\frac1{\sqrt{N_n(\blx)}}\sum_i\ind_{\{\bx_i=\blx\}}
(T_i-\hat\pi_n(\blx))\phi(\bz_i)=o_p(1).
\end{equation}
For the residual terms, define
\[
\boldsymbol d_i=
\begin{pmatrix}
\ind_{\{\bx_i=\blx\}}T_i\varepsilon_{1,i}(\blx)\\
\ind_{\{\bx_i=\blx\}}(1-T_i)\varepsilon_{0,i}(\blx)
\end{pmatrix},\qquad
b_i=\Pr(T_i=1\mid\mf_{i-1},\bx_i=\blx).
\]
The outcome model and sequential randomization give
$\tE(\boldsymbol d_i\mid\mf_{i-1})=0$. Also,
$\ind_{\{\bx_i=\blx\}}T_i-p_{\blx}b_i$ is a bounded martingale
difference, and $n^{-1}\sum_i b_i
=N_{n,1}(\blx)/(np_{\blx})+o_p(1)
\ip\rho_{\bth_0}(\blx).$
Independence of the errors from covariates and past observations,
together with sequential randomization, therefore yields
\[
\frac1n\sum_i\tE(\boldsymbol d_i\boldsymbol d_i^{\T}\mid\mf_{i-1})
\ip p_{\blx}\operatorname{diag}\{
\rho_{\bth_0}(\blx)\sigma_{1,\blx}^2,
(1-\rho_{\bth_0}(\blx))\sigma_{0,\blx}^2\}.
\]
The off-diagonal entries are zero because $T_i(1-T_i)=0$.
To verify the Lindeberg condition, let
$H_i=\varepsilon_{1,i}(\blx)^2+\varepsilon_{0,i}(\blx)^2$.
For each $a>0$,
\[
\tE\left[\frac1n\sum_i\tE\{
\|\boldsymbol d_i\|^2\ind_{\{\|\boldsymbol d_i\|>a\sqrt n\}}
\mid\mf_{i-1}\}\right]
\le p_{\blx}\tE\{H_i\ind_{\{H_i>a^2n\}}\mid\bx_i=\blx\}
\to0.
\]
The right side tends to zero by integrability and the common distribution
of the potential errors. Markov's inequality establishes conditional
Lindeberg in probability. The martingale CLT \cite{martclt}, followed by
$N_n(\blx)/n\to p_{\blx}$ a.s., gives
\[
\frac1{\sqrt{N_n(\blx)}}\sum_i\boldsymbol d_i
\id \mathcal N\left(0,
\operatorname{diag}\{\rho_{\bth_0}(\blx)\sigma_{1,\blx}^2,
(1-\rho_{\bth_0}(\blx))\sigma_{0,\blx}^2\}\right).
\]
Substitution into \eqref{eq:exactgeneral}, using
\eqref{eq:cb-inference-feature} and allocation consistency, proves the
claimed CLT with variance $V_{\rm dim}^{\rm CB}(\blx)$.
It also implies consistency since $N_n(\blx)\to\infty$.

We next prove consistency of the variance estimator. This argument
will also be used in the proof for CARA-FB. Let $B(\bz)$ be a vector of
regressors such that $\tE\{B(\bz)B(\bz)^{\T}\}$ is positive definite and
$\tE\|B(\bz)\|^4<\infty$, and set $D_i=(T_i,B(\bz_i)^{\T})^{\T}$. Then, take $B(\bz)=\phi(\bz)$ and
$\eta=(\tau(\blx),(\beta_{\blx}+\mu_0(\blx)\mathbf{a})^{\T})^{\T}$.
Since $\mathbf{a}^{\T}\phi(\bz)=1$ almost surely, this is an equivalent
parametrization of \eqref{eq:ols}. Moreover, Assumption~\ref{assum::subgaussian} already implies $\tE\|\phi(\bz)\|^4<\infty$, so no additional moment condition is required. Let $\hat\eta$ be its OLS estimate, let
$e_i=T_i\varepsilon_{1,i}(\blx)+(1-T_i)\varepsilon_{0,i}(\blx)$, and write
$\hat e_i=Y_i-D_i^{\T}\hat\eta$. On the subgroup, $Y_i=D_i^{\T}\eta+e_i$.

Next, we establish OLS consistency. For a coefficient direction $u=(u_T,u_B^{\T})^{\T}$, let $q>0$
be a common lower bound for both treatment assignment probabilities.
Then
\[
\tE\{(u^{\T}D_i)^2\mid\mf_{i-1},\bx_i=\blx\}
\ge q\tE\big[(u_B^{\T}B(\bz))^2
+(u_T+u_B^{\T}B(\bz))^2\big].
\]
This is a positive definite quadratic form. If it is zero, positive
definiteness of $\tE(BB^{\T})$ gives $u_B=0$, and then $u_T=0$.
The difference between $n^{-1}\sum \ind_{\{\bx_i=\blx\}}D_iD_i^{\T}$ and its predictable
mean is $o_p(1)$ entrywise by a martingale second-moment bound and finite
fourth regressor moments. Thus $N_n(\blx)^{-1}\sum \ind_{\{\bx_i=\blx\}}D_iD_i^{\T}$ has smallest
eigenvalue bounded away from zero in probability. Since $\tE(e_i\mid\mf_{i-1},\bx_i,\bz_i,T_i)=0$,
$\tE(e_i^2\mid\mf_{i-1},\bx_i=\blx,\bz_i,T_i)
\leq\max_{t=0,1}\sigma_{t,\blx}^2$, and
$\sup_i\tE\|D_i\|^2<\infty$, martingale orthogonality gives
\[
\tE\left\|\frac1n\sum_{i=1}^n
\ind_{\{\bx_i=\blx\}}D_ie_i\right\|^2=O(n^{-1}),
\]
so $n^{-1}\sum_{i=1}^n\ind_{\{\bx_i=\blx\}}D_ie_i
=O_p(n^{-1/2})$. The OLS equations give
$\hat\eta-\eta=O_p(n^{-1/2})$.

To justify the residual-square law of large numbers, fix a truncation level $M>0$ and write $J_i=\ind_{\{\bx_i=\blx\}}\ind_{\{T_i=t\}}$,
$A_i=\varepsilon_{t,i}(\blx)^2$, $A_i^{(M)}=A_i\wedge M$, and
$m_M=\tE(A_i^{(M)}\mid \ind_{\{\bx_i=\blx\}}=1)$. Independence of upcoming errors and covariates, together with sequential
exogeneity, makes $J_i(A_i^{(M)}-m_M)$ a bounded martingale difference.
Hence
\[
\tE\left|\frac1n\sum_iJ_i(A_i^{(M)}-m_M)\right|^2
\le\frac{M^2}{n}\to0.
\]
The remainder obeys the uniform bound
\[
\tE\left|\frac1n\sum_iJ_i\{(A_i-A_i^{(M)})
-(\sigma_{t,\blx}^2-m_M)\}\right|
\le2p_{\blx}\tE\{A_i-A_i^{(M)}\mid \ind_{\{\bx_i=\blx\}}=1\}\to0
\]
 as $M\to\infty$. First let $n\to\infty$, then $M\to\infty$.
This proves $n^{-1}\sum_iJ_i(A_i-\sigma_{t,\blx}^2)\ip0$.
Consequently, arm averages of true squared residuals converge to
$\sigma_{t,\blx}^2$. Further,
\[
N_n(\blx)^{-1}\sum_i \ind_{\{\bx_i=\blx\}}(\hat e_i-e_i)^2
\le\|\hat\eta-\eta\|^2N_n(\blx)^{-1}\sum_i \ind_{\{\bx_i=\blx\}}\|D_i\|^2=o_p(1).
\]
Cauchy--Schwarz, tightness of $N_n(\blx)^{-1}\sum \ind_{\{\bx_i=\blx\}}e_i^2$, and positive
limiting arm proportions show the same limits for fitted residuals. Hence $\hat\sigma_{t,\blx}^2\ip\sigma_{t,\blx}^2$ for $t=0,1$.
Together with $\hat\pi_n(\blx)\to\rho_{\bth_0}(\blx)\in(0,1)$,
this proves consistency of the stated CARA-CB variance estimator.
\end{proof}

\subsection{Proof of Theorem~\ref{t:dim}}
\begin{proof}
Let $S_\Phi=\sum_i \ind_{\{\bx_i=\blx\}}\phi(\bz_i)$ and
$E_t=\sum_i \ind_{\{\bx_i=\blx\}}\ind_{\{T_i=t\}}\varepsilon_{t,i}(\blx)$. We have
\begin{eqnarray}\label{eq:dimexact}
\nonumber \sqrt{N_n(\blx)}(\hat\tau_{\rm dim}(\blx)-\tau(\blx))
&=&\frac{E_1}{\sqrt{N_n(\blx)}\hat\pi_n(\blx)}
-\frac{E_0}{\sqrt{N_n(\blx)}(1-\hat\pi_n(\blx))} \\
& & \quad +\frac{\beta_{\blx}^{\T}}{\hat\pi_n(\blx)(1-\hat\pi_n(\blx))}
\frac{\sum_i \ind_{\{\bx_i=\blx\}}(T_i-\hat\pi_n(\blx))\phi(\bz_i)}{\sqrt{N_n(\blx)}},
\end{eqnarray}
\begin{equation}\label{eq:balanceexact}
  \sum_i \ind_{\{\bx_i=\blx\}}(T_i-\hat\pi_n(\blx))\phi(\bz_i) =\bl_n(\blx)+\sum_i \ind_{\{\bx_i=\blx\}}(\rho_{\hat\bth_{i-1}}(\blx)-\rho_{\bth_0}(\blx))\phi(\bz_i)
+(\rho_{\bth_0}(\blx)-\hat\pi_n(\blx))S_\Phi.
\end{equation}

Because $\rho_{\hat\bth_{i-1}}(\blx)$ is predictable and the new feature is centered and
independent of the history and subgroup indicator, the middle sum in
\eqref{eq:balanceexact} is a martingale. Its orthogonal increments give
\[
\tE\left\|n^{-1/2}\sum_i \ind_{\{\bx_i=\blx\}}(\rho_{\hat\bth_{i-1}}(\blx)-\rho_{\bth_0}(\blx))\phi(\bz_i)\right\|^2
=\frac{p_{\blx}\tE\|\phi(\bz)\|^2}{n}\sum_i\tE(\rho_{\hat\bth_{i-1}}(\blx)-\rho_{\bth_0}(\blx))^2\to0.
\]
Here boundedness and convergence in probability of $\rho_{\hat\bth_{i-1}}(\blx)$ imply convergence
of its squared error in expectation; Ces\`aro averaging completes the bound.
Together with $N_n(\blx)/n\ip p_{\blx}$, stability, and the ordinary covariate CLT,
\begin{equation}\label{eq:featureexpansion}
\frac{\sum_i \ind_{\{\bx_i=\blx\}}(T_i-\hat\pi_n(\blx))\phi(\bz_i)}{\sqrt{N_n(\blx)}}
=(\rho_{\bth_0}(\blx)-\nu_{\bth_0}(\blx))\frac{S_\Phi}{\sqrt{N_n(\blx)}}+o_p(1).
\end{equation}

Let $b_i=\tE\{P(T_i=1\mid\mf_{i-1},\bx_i=\blx,\phi(\bz_i))
\mid\mf_{i-1}\}$. The bounded differences
$\ind_{\{\bx_i=\blx\}}T_i-p_{\blx}b_i$ are martingale differences, and allocation consistency gives
$n^{-1}\sum_i b_i\ip\nu_{\bth_0}(\blx)$.
The vector increments
\[
\big(\ind_{\{\bx_i=\blx\}}T_i\varepsilon_{1,i}(\blx),\ \ind_{\{\bx_i=\blx\}}(1-T_i)\varepsilon_{0,i}(\blx),\ \ind_{\{\bx_i=\blx\}}\phi(\bz_i)^{\T}\big)^{\T}
\]
are martingale differences with respect to the full-enrollment filtration.
Their conditional covariance sums divided by $n$ converge to
\[
p_{\blx}\operatorname{diag}\{\nu_{\bth_0}(\blx)\sigma_{1,\blx}^2,(1-\nu_{\bth_0}(\blx))\sigma_{0,\blx}^2,\Sigma_\phi\}.
\]
The residual cross-product is zero because $T_i(1-T_i)=0$;
residual--feature cross-moments vanish by conditional mean zero.
Let $\boldsymbol d_i$ denote the preceding vector increment and set
$H_i=\varepsilon_{1,i}(\blx)^2+\varepsilon_{0,i}(\blx)^2+\|\phi(\bz_i)\|^2$,
using the fixed subgroup's potential errors. Then
$\|\boldsymbol d_i\|^2\le \ind_{\{\bx_i=\blx\}}H_i$ and $\tE(H_i\mid \ind_{\{\bx_i=\blx\}}=1)<\infty$.
For each $c>0$, the Lindeberg sum satisfies
\[
\tE\left[\frac1n\sum_i
\tE\{\|\boldsymbol d_i\|^2\ind_{\{\|\boldsymbol d_i\|>c\sqrt n\}}\mid\mf_{i-1}\}\right]
\le p_{\blx}\tE\{H_i\ind_{\{H_i>c^2n\}}\mid \ind_{\{\bx_i=\blx\}}=1\}\to0.
\]
Thus the conditional Lindeberg condition holds in probability by
Markov's inequality. The vector martingale CLT and
$N_n(\blx)/n\ip p_{\blx}$ therefore yield a joint Gaussian limit for
$(E_1,E_0,S_\Phi)/\sqrt{N_n(\blx)}$ with the displayed covariance divided by $p_{\blx}$.
Substituting this limit and \eqref{eq:featureexpansion} into
\eqref{eq:dimexact}, we obtain the variance in \eqref{eq:dimvar}. The resulting boundedness in probability of the
normalized estimation error also gives
$\hat\tau_{\rm dim}(\blx)\ip\tau(\blx)$.

For variance estimation, apply the OLS and residual-square arguments in
the proof of Theorem~\ref{t:dim-cb} with
$B(\bz)=(1,\phi(\bz)^{\T})^{\T}$. By centering,
\[
\tE\{B(\bz)B(\bz)^{\T}\}
=\operatorname{diag}(1,\Sigma_\phi),
\]
which is positive definite, and the sub-Gaussian assumption gives the required fourth regressor moment. The two limiting arm proportions are
now $\nu_{\bth_0}(\blx)$ and $1-\nu_{\bth_0}(\blx)$, both strictly positive. Thus the same
normal-equation and truncation arguments give
\[
\hat\beta_{\blx}\ip\beta_{\blx},\qquad
\hat\sigma_{t,\blx}^2\ip\sigma_{t,\blx}^2\quad(t=0,1).
\]
The i.i.d. covariate law of large numbers and $N_n(\blx)/n\to p_{\blx}$
also yield $\bar\phi_n(\blx)\ip0$ and
$\hat\Sigma_{\phi,n}(\blx)\ip\Sigma_\phi$.
Finally, target and allocation consistency imply
\[
\frac{\rho_{\hat\bth_n}(\blx)-\hat\pi_n(\blx)}
{\hat\pi_n(\blx)\{1-\hat\pi_n(\blx)\}}
\ip\frac{\rho_{\bth_0}(\blx)-\nu_{\bth_0}(\blx)}
{\nu_{\bth_0}(\blx)\{1-\nu_{\bth_0}(\blx)\}}.
\]
Substituting these limits into \eqref{eq:vest} proves
$\hat V_{\rm dim}^{\rm FB}(\blx)\ip V_{\rm dim}^{\rm FB}(\blx)$.
\end{proof}
\end{appendix}
\end{document}